\documentclass[11pt, a4paper] {article}
\usepackage{amsmath,amssymb, amsthm}
\usepackage{indentfirst}
\usepackage{bm}
\usepackage{cite}
\usepackage{graphicx}
\usepackage{verbatim}
\usepackage{wrapfig}
\usepackage{framed,color}
\definecolor{shadecolor}{gray}{0.95}
\usepackage{fancybox}
\usepackage{ulem}%\uline{} math OK., \uuline,uwave,sout,xout,
\definecolor{shadecolor}{gray}{0.95}
\usepackage{afterpage}
\usepackage{multirow}
\numberwithin{equation}{section}
\usepackage{ascmac}
\usepackage{makeidx}
\usepackage[italicdiff]{physics}
\usepackage{cases}
\usepackage{mathtools,slashed}
\usepackage{mathrsfs}
\usepackage{caption}
\usepackage{subcaption}
\usepackage{tikz}
\usetikzlibrary{intersections,calc,arrows.meta}
\usepackage[compat=1.1.0]{tikz-feynhand}
\usepackage{feynmf}
\usepackage{amsthm}
\usepackage{hyperref}
\hypersetup{% hyperref options
setpagesize=false,
 bookmarksnumbered=true,%
 bookmarksopen=true,%
 colorlinks=true,%
 linkcolor=blue,
 citecolor=blue,
}
\usepackage{tensor}
\usepackage{here}
\usepackage{titlesec}
\usepackage{ulem}
\usepackage{xcolor}
\makeindex
\newcommand{\ctext}[1]{\raise0.2ex\hbox{\textcircled{\scriptsize{#1}}}}

\begin{document}
\begin{flushright}
\end{flushright}
\begin{center}
 {\LARGE\bf Extrahilltop Inflation}
 \vskip 1.0cm
{\large
Kentaro Kojima$^{a,}$\footnote{E-mail:~kojima@artsci.kyushu-u.ac.jp}, Yuri Okubo$^{b,}$\footnote{E-mail:~okubo.yuri226@gmail.com}, Yuki Yamamoto$^{c,}$\footnote{E-mail:~yamamoto.yuki.918@s.kyushu-u.ac.jp}}
%フットノートにメールアドレスや所属を載せる
\vskip .5cm
{\it
$^a$ Faculty of Arts and Science, Kyushu University, Fukuoka 819-0395, Japan\\%
$^b$ Independent Researcher, Fukuoka, Japan\\%
$^c$ Graduate School of Science, Kyushu University, Fukuoka 819-0395, Japan
}\\
\vskip 1.5cm
\begin{abstract}
We propose extrahilltop inflation, a class of hilltop-like inflation models based on the effective potential for the Wilson-line phase of a five-dimensional $U(1)$ gauge theory. By imposing algebraic relations among the charges and degrees of freedom of bulk matter fields with degenerate masses, we systematically cancel lower-order terms in the one-loop effective potential to realize flat maxima of arbitrary even order. We compare the minimal quartic, sextic, and octic models with current cosmic microwave background (CMB) and baryon acoustic oscillation constraints. For a vanishing field-independent contribution to the potential and our benchmark e-folding numbers, higher-order models are consistent with the CMB constraints over a broader range of the tensor-to-scalar ratio than the quartic model. The scalar perturbation amplitude constrains the bulk masses to be a few times larger than the compactification scale, which is typically of order $10^{-2}M_P$ for the parameters considered. Our estimates suggest that two-loop corrections are sufficiently suppressed in the relevant parameter regions and that higher-winding corrections are small for the minimal quartic model with sufficiently large bulk masses, whereas bulk mass splittings can restore the canceled lower-order terms. We also discuss the conditions under which the compactification radius can be treated as constant. When the field-independent contribution is fixed to reproduce the observed cosmological constant at the potential minimum, our potential slow-roll treatment with matter-like reheating gives $N_{\max}\simeq57.4$ within the scanned parameter range. Within this approximation, the predictions of all three minimal models remain outside the current 95\% observational contours even in the limit of instantaneous reheating.
\end{abstract}
\end{center}
\vskip 1.0cm
\newpage
\section{Introduction} \label{Sec1}
\vspace{-3mm}
Cosmic inflation provides a standard framework for resolving the horizon and flatness problems of Big Bang cosmology and for generating the primordial perturbations that seed the observed large-scale structure of the Universe~\cite{Guth:1980zm,Linde:1981mu,Albrecht:1982wi}. Precision measurements of the cosmic microwave background (CMB) have established that these primordial fluctuations are nearly scale-invariant and approximately Gaussian, while placing increasingly stringent constraints on inflationary observables. In particular, the Planck satellite provided precise all-sky measurements of CMB anisotropies, strongly restricting the parameter space of inflationary models~\cite{Planck:2018jri}, while BICEP/Keck polarization measurements further tightened the upper bound on primordial tensor modes~\cite{BICEP:2021xfz}. More recently, the Atacama Cosmology Telescope (ACT) has demonstrated the impact of high-resolution, small-scale CMB measurements on the inferred inflationary parameters, stimulating renewed discussion of the preferred scalar spectral index~\cite{AtacamaCosmologyTelescope:2025blo,AtacamaCosmologyTelescope:2025nti}. High-resolution temperature and polarization measurements by the South Pole Telescope (SPT), particularly SPT-3G, now provide another major ingredient in precision CMB analyses~\cite{SPT-3G:2026krg}. Combined analyses of Planck, ACT DR6, SPT-3G, and BICEP/Keck data, together with baryon acoustic oscillation measurements (BAO) from DESI DR2, have further sharpened the observational tests of inflationary models~\cite{Balkenhol:2025wms,DESI:2025zgx}. These developments motivate a renewed examination of inflationary model building under current observational constraints.

Among single-field inflationary scenarios, hilltop inflation provides a broad class of models in which slow-roll inflation occurs near a sufficiently flat local maximum of the inflaton potential~\cite{Boubekeur:2005zm,Lyth:1998xn,Martin:2013tda,Kohri:2007gq}. Such models can accommodate a small tensor-to-scalar ratio while remaining consistent with current observational constraints, provided the potential parameters are appropriately chosen. In particular, quartic hilltop inflation, where the leading term of the inflaton potential around the maximum is quartic, has been extensively studied as a simple example of this class~\cite{Boubekeur:2005zm,Dimopoulos:2020kol}. From a microscopic point of view, it is important to explain the origin of the inflaton potential and its stability under radiative corrections within an underlying particle physics theory. Obtaining a sufficiently flat local maximum, however, requires control over lower-order operators and radiative or ultraviolet corrections for the potential~\cite{Lyth:1998xn}. This motivates the search for a microscopic theory in which an underlying mechanism, such as a symmetry, protects the flatness of the potential.

Natural inflation is a well-known inflationary model protected by the underlying symmetry, in which the inflaton is identified with a pseudo-Nambu-Goldstone boson (pNGB) whose approximate shift symmetry protects the flatness of its periodic potential against radiative corrections~\cite{Freese:1990rb,Adams:1992bn}. This idea can be realized in higher-dimensional gauge theories, where the extra-dimensional component of a gauge field appears as a scalar degree of freedom in the four-dimensional effective theory. The phase of the Wilson line winding around the compact extra dimension can acquire a finite effective potential through quantum effects associated with that dimension~\cite{Hosotani:1983xw,Hosotani:1988bm}. This mechanism underlies extranatural inflation, in which the Wilson-line phase and its potential are protected by the higher-dimensional gauge symmetry and its nonlocal effect~\cite{Arkani-Hamed:2003xts}. The Wilson-line phase as a scalar field, derived from higher-dimensional gauge fields, has subsequently been explored in inflation and other cosmological settings~\cite{Inami:2010ke,Hirose:2021xbs,Pilo:2003gu,Kojima:2022fgo}.

The effective potential for the Wilson-line phase in extranatural inflation can also accommodate the flat maxima characteristic of hilltop inflation. For instance, Ref.~\cite{Croon:2014dma} showed that an appropriate choice of charged bulk fields can cancel the quadratic term around a potential maximum, leaving a quartic term. More generally, algebraic conditions for the systematic cancellation of lower-order terms around minima in the effective potential were derived in Ref.~\cite{Kojima:2022fgo} in the context of early dark energy. In this work, we apply these cancellation conditions to construct flat maxima of arbitrary even order in a five-dimensional (5D) $U(1)$ gauge theory by requiring the leading nontrivial coefficient in the expansion around an extremum to be negative. In the simplest case, the resulting potential has a quartic maximum and reproduces the field-dependent part of a two-harmonic potential studied in the context of multi-natural inflation~\cite{Czerny:2014wza}. By imposing additional cancellation conditions, we can systematically realize sextic, octic, and higher-order maxima. This construction combines the flat maxima characteristic of hilltop inflation with the protection of the Wilson-line potential by higher-dimensional gauge symmetry. We call this class of models ``extrahilltop inflation.''

We focus primarily on the minimal quartic extrahilltop model and investigate its inflationary dynamics and observational predictions in detail. In particular, we clarify its relation to quartic hilltop inflation, confront its predictions with the latest CMB and BAO constraints, and use the scalar perturbation amplitude to translate the observationally allowed region into constraints on the underlying 5D parameters. We also study the minimal sextic and octic cases to clarify how the order of the flat maximum affects inflationary predictions. We consider two choices for the field-independent contribution to the effective potential. For one choice, we set the field-independent contribution to zero and analyze the inflationary predictions of the field-dependent extrahilltop potential. Because the flat maximum is generated by cancellation in the potential yielded by one-loop effects, contributions neglected in the leading approximation can spoil these cancellations and modify the inflationary predictions. We therefore examine the quantitative reliability of the minimal construction against two-loop effects and higher-winding contributions. In addition, we consider how the inflationary predictions in our model are sensitive to bulk-mass splittings and discuss the conditions under which the compactification radius can be treated as constant. For the other choice, we fix the field-independent contribution so that the potential minimum reproduces the observed cosmological constant in our Universe and examine the corresponding inflationary predictions, taking into account the reheating history. Assuming a matter-dominated equation of state during reheating, we find that the minimal quartic, sextic, and octic models considered here remain outside the current observationally allowed regions even in the limit of instantaneous reheating.

This paper is organized as follows. In Sec.~\hyperref[Sec2]{2}, we briefly review slow-roll inflation driven by a single scalar field and introduce hilltop and natural/extranatural inflation as benchmark models. Sec.~\hyperref[Sec3]{3} is devoted to the setup of 5D $U(1)$ gauge theory and to extrahilltop potentials derived from the effective potential for the Wilson-line phase. In Sec.~\hyperref[Sec4]{4}, we analyze the inflationary predictions of the extrahilltop models and derive constraints on the underlying 5D parameters from current cosmological observations. Sec.~\hyperref[Sec5]{5} examines the validity of the one-loop and leading-winding approximations, the sensitivity to bulk-mass splittings, and the conditions for treating the compactification radius as constant. Sec.~\hyperref[Sec6]{6} investigates the inflationary predictions after fixing the field-independent contribution so that the potential minimum reproduces the nearly zero cosmological constant observed in our Universe, taking into account the reheating history. We summarize our results and discuss possible future directions in Sec.~\hyperref[Sec7]{7}.
\section{Inflationary dynamics and benchmark models} \label{Sec2}
\vspace{-3mm}
We first review the basic dynamics of slow-roll inflation driven by a single scalar field and the observables relevant to our analysis, and then introduce hilltop and natural/extranatural inflation as benchmark models. In particular, the quartic hilltop potential provides a phenomenological benchmark for the flat local maximum of the potential constructed in our model, while natural and extranatural inflation provide benchmarks for periodic potentials protected by shift symmetry. We aim to construct a hilltop-like potential within a higher-dimensional gauge theory while retaining the periodic structure and the protection by gauge symmetry found in extranatural inflation.

The inflationary dynamics can be effectively described within the slow-roll approximation~\cite{Lyth:1998xn,Martin:2013tda}. In this framework, inflation occurs when a scalar field called the inflaton evolves sufficiently slowly on a nearly flat potential, so that its potential energy dominates the total energy density and drives an accelerated expansion of the universe. Therefore, the shape of the inflaton potential plays a central role in determining the inflationary dynamics and the resulting observable predictions. Let $\phi$ denote the inflaton field, $V(\phi)$ the inflaton potential, and $M_P=2.4\times10^{18}~\mathrm{GeV}$ the reduced Planck mass. The flatness of the potential is evaluated by the slow-roll parameters $\varepsilon(\phi)$, $\eta(\phi)$, defined as
\begin{align}
\varepsilon(\phi)=\frac{M_P^2}{2}\left(\frac{V^\prime(\phi)}{V(\phi)}\right)^2, \qquad \eta(\phi)=M_P^2\frac{V^{\prime\prime}(\phi)}{V(\phi)}, \label{2.1}
\end{align}
where $V^\prime=dV/d\phi$ and $V^{\prime\prime}=d^2V/d\phi^2$. These parameters quantify the slope and the curvature of the potential, respectively. Inflation takes place when the slow-roll conditions $\varepsilon,|\eta|\ll1$ are satisfied. We denote by $\phi_{\text{end}}$ the inflaton value at the end of inflation, which is defined by $\varepsilon_H\equiv-\dot{H}/H^2=1$. In Secs.~\hyperref[Sec4]{4} and \hyperref[Sec5]{5}, we estimate $\phi_{\text{end}}$ by the condition $\varepsilon(\phi_{\text{end}})=1$ or $|\eta(\phi_{\text{end}})|=1$, whichever is reached first, as an indication of the breakdown of the slow-roll approximation. In Sec.~\hyperref[Sec6]{6}, we instead use $\varepsilon(\phi_{\text{end}})=1$ as an approximate condition for the end of inflation. Let $a$ denote the scale factor and $a_{\text{end}}$ its value at the end of inflation. The e-folding number is defined as $N(a)\equiv\ln(a_{\text{end}}/a)$, i.e., the logarithmic growth of the scale factor from $a$ to $a_{\text{end}}$. In the case that a mode with the comoving wavenumber $k$ exits the horizon when the inflaton takes the value $\phi_*$, we define the scale factor and the e-folding number as $a_*$ and $N\equiv N(a_*)$, respectively. In this case, the slow-roll approximation gives
\begin{align}
N\simeq\frac{1}{M_P^2}\int^{\phi_*}_{\phi_{\text{end}}}\frac{V(\phi)}{V^\prime(\phi)}d\phi. \label{2.2}
\end{align}
Although $N=50\mathrm{-}60$ is commonly adopted, its precise value depends on post-inflationary dynamics and can fall outside this range~\cite{Dai:2014jja}. Specifically, coherent oscillations of the inflaton around the minimum of the potential, its perturbative decay into the Standard Model or other fields, and possible non-perturbative particle-production effects determine the reheating history. As a result, the effective equation of state and reheating temperature determine the relation between the pivot scale and the e-folding number $N$~\cite{Kofman:1997yn,Amin:2014eta}. Once $\phi_{\text{end}}$ is determined, $\phi_*$ depends on a given value of $N$. In Secs.~\hyperref[Sec4]{4} and \hyperref[Sec5]{5}, we adopt the benchmark values $N=50$ and $60$, while in Sec.~\hyperref[Sec6]{6}, we determine $N$ for given reheating conditions.

The observable predictions of inflationary models correspond to the power spectra of primordial scalar and tensor perturbations, denoted by $\mathcal{P}_{\mathcal{R}}(k)$ and $\mathcal{P}_h(k)$. We evaluate the observables when the pivot scale $k_*=0.05~\mathrm{Mpc}^{-1}$ exits the horizon, corresponding to $\phi=\phi_*$. At this pivot scale, the scalar spectral index $n_s$ and the tensor-to-scalar ratio $r$ are given by
\begin{align}
n_s(\phi_*)-1=\frac{d\ln\mathcal{P}_{\mathcal{R}}(k)}{d\ln k}\bigg|_{k=k_*}\simeq-6\varepsilon(\phi_*)+2\eta(\phi_*), \qquad r(\phi_*)=\frac{\mathcal{P}_h(k)}{\mathcal{P}_{\mathcal{R}}(k)}\bigg|_{k=k_*}\simeq16\varepsilon(\phi_*). \label{2.3}
\end{align}
The spectral index $n_s$ parametrizes the scale dependence of the power spectrum of the scalar perturbation, and $n_s=1$ corresponds to the strictly scale-invariant scalar perturbation. The tensor-to-scalar ratio is the ratio of the tensor power spectrum to the scalar power spectrum at $k_*$ and is directly related to the amplitude of primordial gravitational waves. For a fixed potential shape and a given $N$, both $n_s$ and $r$ are independent of the overall normalization of the potential. Furthermore, the amplitude of the power spectrum for the primordial scalar perturbation
\begin{align}
A_s(\phi_*) \simeq \frac{V(\phi)^3}{12\pi^2 M_P^6 V^{\prime}(\phi)^2}\bigg|_{\phi=\phi_*} \label{2.4}
\end{align}
is another key inflationary observable. This parameter fixes the overall normalization and characterizes the energy scale of the potential. Therefore, in this work, we must determine $\phi_{\text{end}}$ for a given potential, solve for $\phi_*$ from the e-folding number, and then evaluate $(n_s, r, A_s)$ at horizon exit.

Precise CMB measurements have steadily tightened the constraints on inflationary observables. Planck 2018 measured the scalar spectral index to be $n_s=0.9649\pm0.0042$ (68\% CL), while its combination with BICEP/Keck measurements tightened the upper bound of the tensor-to-scalar ratio corresponding to primordial tensor modes~\cite{Planck:2018jri,BICEP:2021xfz}. In the base $\Lambda$CDM model, the combination of Planck data, high-$\ell$ CMB measurements from ACT DR6, CMB lensing, and DESI BAO data (P-ACT-LB) yielded a higher scalar spectral index, $n_s=0.9743\pm0.0034$ (68\% CL)~\cite{AtacamaCosmologyTelescope:2025blo}. An analysis allowing for primordial tensor modes and including BICEP/Keck data through 2018 (P-ACT-LB-BK18) yielded $r<0.038$ (95\% CL)~\cite{AtacamaCosmologyTelescope:2025nti}. More recently, the combination of Planck, ACT, and SPT-3G data with BICEP/Keck measurements (SPA+BK) yielded $n_s=0.9682\pm0.0032$ (68\% CL) and $r<0.034$ (95\% CL), bringing the preferred value of $n_s$ closer to the Planck 2018 result~\cite{SPT-3G:2026krg,Balkenhol:2025wms}. Adding DESI DR2 BAO data left the upper limit on $r$ essentially unchanged but shifted the scalar spectral index upward to $n_s=0.9728\pm0.0029$ (68\% CL)~\cite{Balkenhol:2025wms,DESI:2025zgx}. Since DESI DR2 BAO does not directly constrain the primordial spectral tilt, this shift arises from correlations among cosmological parameters. These results show that while the upper bound on $r$ from BICEP/Keck remains robust, the preferred value of $n_s$ is sensitive to the combination of current CMB and BAO datasets. These developments have motivated renewed studies of inflationary potentials favored by these observations.

To construct an inflationary model that preserves the naturalness of a flat potential and yields observable inflationary predictions, we use natural/extranatural inflation models and the hilltop inflation model as benchmarks. Natural inflation is a well-known inflationary model with a periodic potential, typically written as~\cite{Freese:1990rb,Adams:1992bn}:
\begin{align}
V(\phi)=V_0\left[1\pm\cos\left(\frac{\phi}{f}\right)\right]. \label{2.5}
\end{align}
$V_0$ is the energy scale of the potential, and $f$ is the decay constant. A shift symmetry, often derived from an approximate global symmetry of pNGB-like bosons, provides a periodic potential as described above~\cite{Freese:1990rb,Adams:1992bn}. It is less susceptible to large radiative corrections and can naturally yield a flat potential, depending on the choice of $f$. However, the simplest natural inflaton potential is disfavored by current observations, mainly because, at fixed $N$, it predicts a scalar spectral index $n_s$ that is too small for small $f$ and a tensor-to-scalar ratio $r$ that is too large for large $f$.

Meanwhile, hilltop inflation refers to a class of models in which slow-roll inflation occurs near a local maximum of the potential~\cite{Boubekeur:2005zm,Kohri:2007gq,Martin:2013tda}, and it can predict a relatively small $r$ and a value of $n_s$ compatible with the current observations. Such models are motivated by the requirement of a sufficiently flat potential and can naturally arise in theories beyond the Standard Model, such as supersymmetry and supergravity. A general hilltop potential can be written as
\begin{align}
V(\phi)=V_0\left[1-\lambda\left(\frac{\phi}{M_P}\right)^p+\cdots\right], \label{2.6}
\end{align}
where $\lambda$ is a coupling constant, $p$ is often taken to be an integer, and the ellipsis denotes higher-order terms stabilizing local minima of the potential. Among this class of models, quartic hilltop inflation, corresponding to $p=4$, has been extensively studied~\cite{Boubekeur:2005zm,Dimopoulos:2020kol,Hoffmann:2021vty}. Previous studies have revisited quartic hilltop inflation in light of updated CMB constraints, deriving analytic predictions for $n_s$ and $r$~\cite{Dimopoulos:2020kol} and examining the effects of higher-order stabilizing terms and reheating in the squared quartic hilltop model~\cite{Hoffmann:2021vty}. In our work, the minimal potential derived from the 5D $U(1)$ gauge theory has a local expansion whose leading nontrivial term is quartic around the maximum. Quartic hilltop inflation therefore provides a benchmark for the local inflationary dynamics near the flat maximum, while extranatural inflation provides benchmarks for the periodic potential protected against local radiative corrections by higher-dimensional gauge symmetry.
\section{5D gauge field as the inflaton}
\label{Sec3}
\vspace{-3mm}
In this section, we briefly review the setup of a 5D $U(1)$ gauge theory that generates the effective inflaton potential, following the construction in Ref.~\cite{Kojima:2022fgo}. In our study, the underlying theory is a 5D $U(1)$ gauge theory in which an extra dimension is compactified on $S^1$ with radius $R$ or the orbifold $S^1/\mathbb{Z}_2$. For compactification on $S^1$, appropriate boundary conditions are imposed on the gauge and matter fields along the compact direction. The bulk matter fields may in general have twisted boundary conditions, which will be parametrized below. For the orbifold $S^1/\mathbb{Z}_2$, $\mathbb{Z}_2$ parity assignments are additionally imposed. Under these boundary conditions, the 5D fields can be expanded in Kaluza-Klein (KK) modes, yielding a tower of four-dimensional fields. In particular, the extra-dimensional component of the gauge field decomposes into a KK zero mode $A_5^{(0)}$  that is a massless scalar field at tree level, and KK nonzero modes with masses depending on the compactification scale.\footnote{For compactification on $S^1$, a massless four-dimensional gauge field $A_\mu^{(0)}$ simultaneously also appears. However, in the case of compactification on $S^1/\mathbb{Z}_2$, these cannot coexist. Concretely, if specific boundary conditions called the conjugate boundary conditions are assumed, $A_5^{(0)}$ can appear as a massless scalar field without incorporating an additional pair of fermions with opposite $\mathbb{Z}_2$ parities to construct invariant mass terms under the boundary conditions~\cite{Haba:2008ar,Kawamura:2011re,Abe:2016tfq}.}  The vacuum expectation value (VEV) of $A_5^{(0)}$, together with the boundary conditions of matter fields, determines the mass spectrum of KK modes. Although the VEV of $A_5^{(0)}$ and the boundary conditions of the matter fields are not invariant under arbitrary $U(1)$ gauge transformations, the KK mass spectrum determined by them is invariant under such $U(1)$ gauge transformations.

$A_5^{(0)}$ can be treated as a dynamical scalar degree of freedom through its relation to the phase of the Wilson line~\cite{Hosotani:1983xw,Hosotani:1988bm}. Focusing on the gauge transformations that correspond to the symmetry of the four-dimensional effective theory, it can be shown that only the VEV of $A_5^{(0)}$ is shifted, while the boundary conditions are kept invariant. The corresponding shift of the Wilson-line phase leaves the Wilson line invariant. We define this phase by
\begin{align}
\theta_5 \equiv 2\pi R \tilde g_4 \langle A_5^{(0)} \rangle , \label{3.1}
\end{align}
where $\tilde g_4$ denotes the effective four-dimensional gauge coupling. In the four-dimensional effective theory, the gauge transformation of $A_5^{(0)}$ corresponds to $\theta_5 \to \theta_5 + 2\pi n \; (n\in\mathbb{Z})$. Although the mass of each KK mode shifts, the overall mass spectrum remains invariant under this transformation.

This scalar degree of freedom $\theta_5$ does not acquire a potential at tree level due to the 5D $U(1)$ gauge symmetry. However, nonlocal quantum effects from the bulk matter fields propagating around an extra dimension $S^1$ generate a one-loop effective potential~\cite{Kojima:2022fgo,Delgado:1998qr, Maru:2006ej}:
\begin{align}
\Delta V_\varphi(\theta_5)=\frac{3n_\varphi M_c^4}{4\pi^2}\sum_{l=1}^{\infty}e^{-lM_\varphi/M_c}
\left[\frac{1}{l^5}+\frac{1}{l^4}\frac{M_\varphi}{M_c}+\frac{1}{3l^3}\frac{M_\varphi^2}{M_c^2}\right]
\cos\left[l\left(q_\varphi\theta_5-2\pi\eta_\varphi\right)\right], \label{3.2}
\end{align}
where $M_c$ is the compactification scale, defined as $(2\pi R)^{-1}$ for both $S^1$ and $S^1/\mathbb{Z}_2$ compactifications~\cite{Kojima:2022fgo}. In the orbifold case, $R$ denotes the radius of the covering circle. In addition, $M_\varphi$ is the mass parameter of bulk matter fields, and $q_\varphi$ denotes the $U(1)$ charge of the bulk matter field.\footnote{We implicitly assumed that a minimum charge is $q=1$ when defining the Wilson-line phase in Eq.~\eqref{3.1}. So, $q_\varphi$ is an integer ratio of the minimum charge; if we take a smaller charge as the minimum charge, the definition of the Wilson-line phase changes.} Here, $l$ is the winding number of bulk matter fields on $S^1$. The parameter $\eta_\varphi$ denotes a twisted phase, a real phase allowed in the boundary condition for the bulk matter field. The coefficient $n_\varphi$ counts the degrees of freedom of the bulk matter fields and takes the value $4$ ($-2$) for a Dirac fermion (a complex scalar) on $S^1$, and $2$ ($-1$) for a Dirac fermion (a complex scalar) on $S^1/\mathbb{Z}_2$. The effective potential is invariant under $\theta_5\to\theta_5+2\pi n$, incorporating the underlying gauge symmetry as mentioned above. Moreover, the effective potential given by Eq.~\eqref{3.2} is the finite part of the one-loop effective potential after omitting the field-independent $l=0$ contribution. The omitted field-independent contribution will be introduced separately below when defining the effective potential used in the inflationary analysis.

%This field-independent contribution, together with the value of the potential in Eq.~\eqref{3.2} at its minimum, contributes to the vacuum energy corresponding to the cosmological constant. These results are physically relevant if additional mechanisms contribute negligibly during inflation but become effective after inflation and adjust the vacuum energy at the post-inflationary minimum without significantly modifying the inflationary dynamics.

%
For bulk matter fields satisfying $M_\varphi/M_c>1$, the effective potential in Eq.~\eqref{3.2} exhibits a nontrivial behavior in which contributions from higher winding modes are exponentially suppressed. In the following, we assume $\eta_\varphi=0$ for simplicity. In this regime, the exponential damping factor $e^{-lM_\varphi/M_c}$ strongly suppresses the contributions from modes with $l\geq2$, and the $l=1$ term gives the dominant contribution. The potential can therefore be approximated as
\begin{align}
\Delta V_\varphi(\theta_5)\simeq\frac{3n_\varphi M_c^4}{4\pi^2}e^{-M_\varphi/M_c}
\left[1+\frac{M_\varphi}{M_c}+\frac{M_\varphi^2}{3M_c^2}\right]\cos(q_\varphi\theta_5). \label{3.3}
\end{align}
We work in the regime where we restrict the bulk mass to sufficiently suppress possible higher-dimensional gravitational contributions. Such gravitational contributions to nonlocal quantum effects are expected to be suppressed by a damping factor $e^{-lM_5/M_c}$, in the same way as the leading winding contributions from matter fields are suppressed by $e^{-M_\varphi/M_c}$. We therefore assume that they are smaller than the matter contributions, which leads to the following constraint on the bulk mass
\begin{align}
M_c<M_\varphi<M_5 , \label{3.4}
\end{align}
where $M_5$ is the 5D Planck mass. For both compactifications, we adopt the covering-circle convention $M_P^2=2\pi R M_5^3$~\cite{Kojima:2022fgo}. In the orbifold case, the five-dimensional Planck mass defined through the Einstein–Hilbert action on the physical interval is $2^{1/3}M_5$, in the absence of localized gravitational terms. Thus, we adopt Eq.~\eqref{3.4} with the common covering-circle convention as a more conservative condition for the orbifold case. Using the relation $M_5^3=M_cM_P^2$, this condition can be rewritten as $1<M_\varphi/M_c<\left(M_P/M_c\right)^{2/3}$. For simplicity, we hereafter assume all bulk matter fields have a common bulk mass. Under this assumption, summing the contributions of all bulk matter fields yields the simplified form of the total effective potential as follows:
\begin{align}
V_{\text{eff}}(\theta_5)=V_0\sum_\varphi n_\varphi \cos(q_\varphi\theta_5)+C_{l=0}, \qquad 
V_0=\frac{3M_c^4}{4\pi^2}e^{-M_\varphi/M_c}\left[1+\frac{M_\varphi}{M_c}+\frac{M_\varphi^2}{3M_c^2}\right], \label{3.5}
\end{align}
where $C_{l=0}$ denotes a constant for the field-independent $l=0$ contribution.

To obtain a potential with flat extrema, we follow the setup of Ref.~\cite{Kojima:2022fgo} and cancel the lower-order terms in the expansion around $\theta_5=0$. Under the degeneracy of the bulk masses assumed above, this can be achieved by imposing algebraic relations among the charges and degrees of freedom of the bulk matter fields. In the present case, the flat extremum at $\theta_5=0$ must be a local maximum, which requires
\begin{align}
\sum_\varphi n_\varphi q_\varphi^{2k}=0 \quad \left(k=1, \dots, n-1\right), \qquad \sum_\varphi (-1)^n n_\varphi q_\varphi^{2n}<0,
\label{3.6}
\end{align}
where the sign of the second condition is opposite to that for the flat minimum in Ref.~\cite{Kojima:2022fgo}. An important feature of these conditions is that the cancellation is determined by discrete microscopic data that cannot receive quantum corrections—$U(1)$ charge assignments and degrees of freedom of bulk matter fields. For a given set of charge magnitudes, we call a model minimal if it satisfies Eq.~\eqref{3.6} with the fewest bulk matter fields under the restriction that fermions and scalars do not share the same charge magnitude. For the minimal $n=2$ case, this condition is satisfied by introducing two Dirac fermions with charge $q$ and a complex scalar with charge $\pm2q$.\footnote{If we impose a common anti-periodic boundary condition $\eta_\varphi=1/2$ on all bulk matter fields, each winding term in Eq.~\eqref{3.2} acquires a factor $(-1)^l$, since $\cos\left[l\left(q_\varphi\theta_5-\pi\right)\right]=(-1)^l\cos(lq_\varphi\theta_5)$. For degenerate bulk masses, the lower-order terms therefore still cancel for each winding. In the leading-winding approximation, the sign change for $l=1$ is equivalent to $n_\varphi\rightarrow-n_\varphi$ in the field-dependent part of Eq.~\eqref{3.5}; consequently, the second condition in Eq.~\eqref{3.6} is inverted, and the matter content corresponds to that presented in Ref.~\cite{Kojima:2022fgo}.} The resulting effective potential is
\begin{align}
V_{\mathrm{eff}}^{(2)}(\theta_5)=V_0\left(8\cos(q\theta_5)-2\cos(2q\theta_5)\right)+C_{l=0}, \label{3.7}
\end{align}
where $V_{\mathrm{eff}}^{(n)}(\theta_5)$ denotes the effective potential of the minimal case whose lowest-order term is $2n$-th order. This potential is actually expanded around $\theta_5=0$ such that the lowest-order term is quartic, as shown below
\begin{align}
V_{\mathrm{eff}}^{(2)}(\theta_5)=6V_0\left(1-\frac{q^4}{6}\theta_5^4+\cdots\right)+C_{l=0}. \label{3.8}
\end{align}
This mechanism allows us to eliminate even-order terms up to a given order, thereby providing the flat maximum necessary for the dynamics of hilltop inflation. In addition, we note that the field-dependent part of Eq.~\eqref{3.7} coincides, up to a field translation and an overall normalization, with a special case of the two-harmonic potential studied in Ref.~\cite{Czerny:2014wza}. In the present construction, the relative coefficients of the two harmonics are determined by the charges and degrees of freedom of the bulk matter fields.

The field-independent contribution does not affect the cancellation conditions in Eq.~\eqref{3.6}, but it changes the inflationary dynamics by modifying the ratios $V^\prime/V$ and $V^{\prime\prime}/V$. In this work, we will consider two choices for the specific value of $C_{l=0}$. In Secs.~\hyperref[Sec4]{4} and \hyperref[Sec5]{5}, we set $C_{l=0}=0$ and study the inflationary predictions of the field-dependent extrahilltop potential, together with the validity of the approximations and assumptions used in its construction. In Sec.~\hyperref[Sec6]{6}, we instead fix $C_{l=0}$ so that the vacuum energy at the potential minimum reproduces the observed cosmological constant in our Universe, and examine the corresponding inflationary predictions while taking into account the reheating history. Therefore, we hereafter refer to such potentials as the ``extrahilltop potential," and the inflationary model driven by the potentials as ``extrahilltop inflation."

Our model inherits the essential theoretical advantages of extranatural inflation while constructing a hilltop-like potential. Extranatural inflation is a variant of natural inflation, derived from a higher-dimensional gauge theory, as in our model, where the Wilson-line phase arising from the extra-dimensional component of the gauge field is treated as the inflaton. Furthermore, the potential is protected by an underlying gauge symmetry, unlike natural inflation, which is severely affected by quantum gravity effects beyond the Planck scale~\cite{Arkani-Hamed:2003xts}. Moreover, since the Wilson line winds around the non-contractible extra dimension $S^1$, the effective potential is generated by nonlocal quantum effects and is therefore protected against local radiative corrections~\cite{Arkani-Hamed:2003xts}. Thus, our model makes the construction of a hilltop-like potential compatible with the gauge symmetry that protects its flatness. Also, throughout this work, we assume that the size of the extra dimension is stabilized before inflation by a sector independent of the Wilson-line sector, so that $R$, or equivalently $M_c$, can be treated as constant. The details of radion stabilization are discussed in Ref.~\cite{Abe:2014eia}. We examine the consistency of this approximation in Sec.~\hyperref[Sec5]{5}.
\section{Inflationary predictions and constraints on the 5D parameters}
\label{Sec4}
\vspace{-3mm}
In this section, we analyze the inflationary predictions of the extrahilltop potential in Eq.~\eqref{3.5} for the choice $C_{l=0}=0$ introduced in Sec.~\hyperref[Sec3]{3}. In Sec.~\hyperref[Sec4.1]{4.1}, following the slow-roll procedure summarized in Sec.~\hyperref[Sec2]{2}, we first study the inflationary predictions of the minimal $n=2$ case given by Eq.~\eqref{3.7} and compare these to those of quartic hilltop inflation in the $n_s$~--~$r$ plane. Subsequently, we derive the potentials in the $n=3$ and $n=4$ cases, identify parameter regions consistent with observations, and clarify how they depend on a certain parameter and on the order $n$ of the flat maximum. In Sec.~\hyperref[Sec4.2]{4.2}, we will use the scalar amplitude $A_s$ of this model to determine the energy scale of the potential and interpret it as constraints on the microscopic parameters of the 5D $U(1)$ gauge theory. In this way, the observables play two complementary roles: $n_s$ and $r$ constrain the shape of the potential, and $A_s$ fixes its overall scale and relates it to the microscopic parameters.
\subsection{Predictions in the $n_s$~--~$r$ plane and their parameter dependence}
\label{Sec4.1}
\vspace{-3mm}
We first introduce a parameter that controls the inflationary predictions and analyze the minimal $n=2$ extrahilltop inflation model, whose potential has a leading nontrivial quartic term around the flat maximum. Note that the canonically normalized inflaton is identified with the VEV of the zero mode of the extra component in a gauge field, $\phi\equiv \ev{A_5^{(0)}}$. Therefore, we will define the dimensionless parameter
\begin{align}
\alpha\equiv\frac{M_P^2}{M_c^2}\tilde{g}_4^2. \label{4.1}
\end{align}
For the choice $C_{l=0}=0$, Eq.~\eqref{3.7} gives the effective potential for the minimal $n=2$ case as
\begin{align}
V_{\text{eff}}^{(2)}(\phi)=V_0\left[8\cos\left(q\sqrt{\alpha}\frac{\phi}{M_P}\right)-2\cos\left(2q\sqrt{\alpha}\frac{\phi}{M_P}\right)\right]. \label{4.2}
\end{align}
In the following analysis, we set the fundamental charge $q=1$. With this charge normalization, the parameter $\alpha$ determines a field displacement that spans one period of the potential of the Wilson-line phase in Planck units. As $\alpha$ decreases, the slope of its potential becomes gentler. Therefore, it plays an important role in controlling the predicted values of $n_s$ and $r$. More generally, $q$ and $\tilde{g}_4$ enter the potential through the combination $q\tilde{g}_4$, so that the predictions depend on $q^2\alpha$.

\begin{figure}[t]
\centering
\includegraphics[width=120mm]{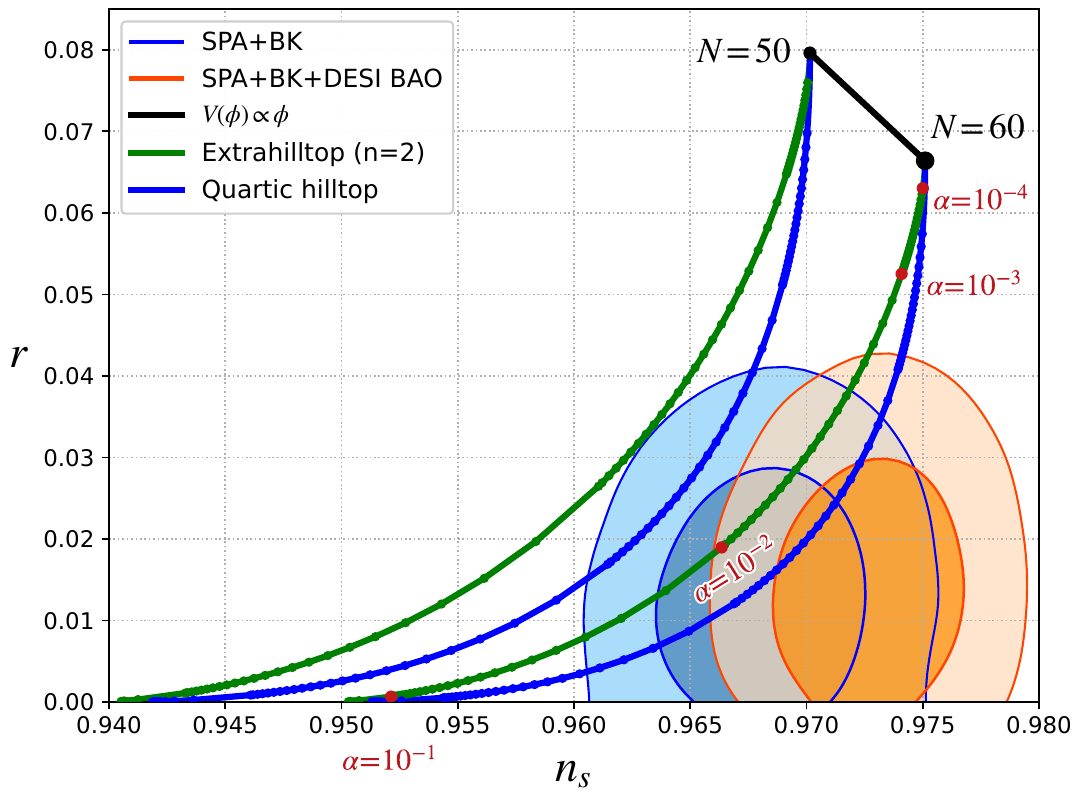}
\caption{The predictions of the minimal $n=2$ extrahilltop inflation model and the quartic hilltop inflation model in the $n_s$~--~$r$ plane. We set $q=1$, and scan the parameter $\alpha$ over the range $10^{-12}\leq\alpha\leq1$ for $N=50,\;60$. The blue and orange shaded regions represent the observational constraints from SPA+BK and SPA+BK+DESI BAO, respectively. The darker and lighter shades correspond to the 68\% and 95\% confidence regions, respectively. The black line shows the predictions of a linear potential $V(\phi)\propto\phi$ for $50\leq N\leq60$, with the black dots corresponding to $N=50$ and $60$. For the minimal $n=2$ extrahilltop inflation model, the condition $\varepsilon(\phi_{\text{end}})=1$ is reached first for small $\alpha$, while $|\eta(\phi_{\text{end}})|=1$ is reached first for $\alpha\gtrsim0.4$ in our numerical scan.}
\label{Figure1}
\end{figure}
Fig.~\hyperref[Figure1]{1} shows the resulting trajectories of the minimal $n=2$ extrahilltop model in the $n_s$~--~$r$ plane by scanning the parameter $10^{-12}\leq\alpha\leq1$, together with the prediction of the quartic hilltop inflation model~\cite{Dimopoulos:2020kol} and the observational constraints from SPA+BK and SPA+BK+DESI BAO~\cite{Balkenhol:2025wms,DESI:2025zgx}. In the small-$\alpha$ region, the resulting trajectories approach those of the quartic hilltop inflation model. As discussed below, inflationary predictions of both models approach the linear-potential limit in this regime. For larger $\alpha$, the periodic structure of the extrahilltop potential becomes significant, and the predicted trajectory deviates from that of the quartic hilltop inflation model.

The e-folding number also affects the predicted trajectory. As shown in Fig.~\hyperref[Figure1]{1}, increasing the e-folding number from $N=50$ to $60$ shifts the predictions toward larger $n_s$ and smaller $r$ in the region relevant to the observational constraints. Within the first-order slow-roll approximation, the $N=50$ trajectory approaches the SPA+BK 95\% contour from the outside, whereas part of the $N=60$ trajectory lies inside it. The inclusion of DESI BAO data, which favors larger values of $n_s$, shifts the corresponding range of $\alpha$ toward smaller values for $N=60$.

Through the dimensionless parameter defined in Eq.~\eqref{4.1}, these constraints on $\alpha$ can be translated into constraints on the ratio $\tilde{g}_4 M_P/M_c$ for the charge normalization $q=1$. Thus, the minimal $n=2$ extrahilltop model interpolates between a regime like quartic hilltop inflation at small $\alpha$ and a regime where periodicity with respect to the Wilson-line phase becomes relevant at larger $\alpha$. The observationally allowed parameter region therefore depends on both the e-folding number and the dataset used in the analysis.

We next consider other models of the extrahilltop potential. As shown in Sec.~\hyperref[Sec3]{3}, by choosing the bulk matter content appropriately, the arbitrary lower-order
terms in the expansion around $\theta_5=0$ can be canceled. We therefore analyze the $n=3$ and $n=4$ cases, whose leading terms around the flat maximum are sixth- and eighth-order, respectively. For the $n=3$ case, a minimal choice satisfying the cancellation condition in Eq.~\eqref{3.6} is given by 15 Dirac fermions with charge $q$, 12 complex scalars with charge $\pm2q$, and a Dirac fermion with charge $\pm3q$. The resulting effective potential is 
\begin{align}
V_{\text{eff}}^{(3)}(\theta_5)=V_0\left(60\cos(q\theta_5)-24\cos(2q\theta_5)+4\cos(3q\theta_5)\right). \label{4.3}
\end{align}
Expanding this potential around $\theta_5=0$, we find that the quadratic and quartic terms are canceled, and the leading nontrivial term is of sextic order,
\begin{align}
V_{\text{eff}}^{(3)}(\theta_5)=40V_0\left(1-\frac{q^6}{20}\theta_5^6+\cdots\right). \label{4.4}
\end{align}
Similarly, for the $n=4$ case, the flat maximum can be implemented by introducing 28 Dirac fermions with charge $q$, 28 complex scalars with charge $\pm2q$, four Dirac fermions with charge $\pm3q$, and a complex scalar with charge $\pm4q$. Then, the effective potential is given by
\begin{align}
V_{\text{eff}}^{(4)}(\theta_5)=V_0\left(112\cos(q\theta_5)-56\cos(2q\theta_5)+16\cos(3q\theta_5)-2\cos(4q\theta_5)\right), \label{4.5}
\end{align}
whose expansion has an eighth-order term as a leading contribution at a flat maximum.

These examples illustrate that the extrahilltop potential is not restricted to cases where the leading order is quartic. In general, once the cancellation conditions in Eq.~\eqref{3.6} are satisfied, hilltop potentials with higher even-order leading terms can be constructed. The bulk matter contents mentioned above are minimal examples of certain charge ratios. If the charge ratios are kept as above, the same functional form of the effective potential is obtained, up to an overall normalization, only when the net coefficients $d_j\equiv\sum_{|q_\varphi|=jq}n_\varphi$ are proportional to those in the corresponding minimal case. On the other hand, different charge ratios can also satisfy the cancellation conditions in Eq.~\eqref{3.6}, so different combinations of cosine functions can implement the same order at the flat maximum. Such constructions generally modify not only the overall normalization but also the global shape of the potential, and can therefore lead to different trajectories in the $n_s$~--~$r$ plane even for the same $n$. In addition, changes in the overall normalization leave $n_s$~--~$r$ trajectories unchanged but do affect the constraints on the bulk mass parameter through $A_s$, as discussed in Sec.~\hyperref[Sec4.2]{4.2}.

\begin{figure}[t]
\centering
\includegraphics[width=120mm]{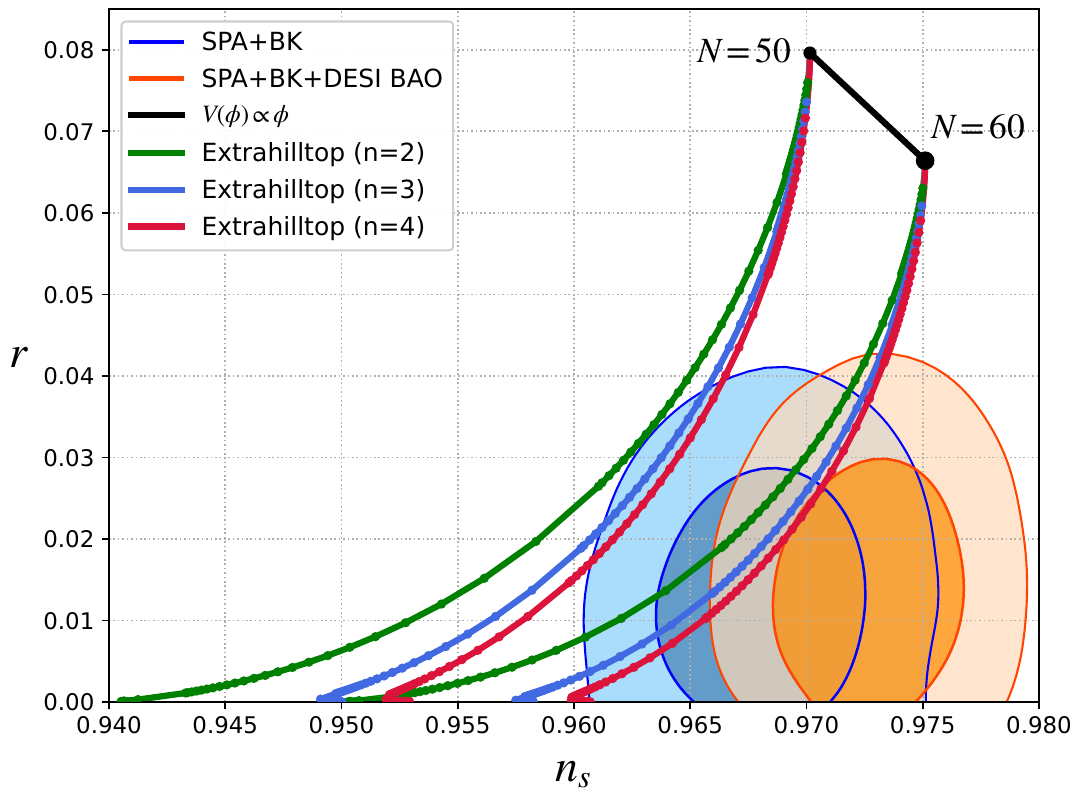}
\caption{The predictions of the minimal $n=2,~3,$ and $n=4$ extrahilltop inflation models in the $n_s$~--~$r$ plane as a linear-linear plot. The parameter $\alpha$ is scanned over the range $10^{-12}\leq\alpha\leq1$, and the curves are shown for $N=50,\;60$. The blue and orange shaded regions represent the observational constraints from SPA+BK and SPA+BK+DESI BAO, respectively. The darker and lighter shades correspond to the 68\% and 95\% confidence regions, respectively.}
\label{Figure2}
\end{figure}

We now compute the inflationary predictions of these higher-order extrahilltop potentials in the $n_s$~--~$r$ plane. Fig.~\hyperref[Figure2]{2} shows the predictions for the minimal $n=2,~3,$ and $n=4$ cases, obtained by scanning $10^{-12}\leq\alpha\leq1$ for $N=50,~60$, together with the SPA+BK and SPA+BK+DESI BAO constraints. At fixed $N$ and $r$, the predicted value of $n_s$ increases with the order $n$ of the flat maximum. For $N=50$, parts of the $n=3$ and $4$ trajectories lie inside the SPA+BK 95\% contour, whereas the $n=2$ trajectory remains outside it. None of the three trajectories enters the SPA+BK+DESI BAO 95\% contour for $N=50$. For $N=60$, the $n=3$ and $4$ trajectories extend to smaller values of $r$ than the $n=2$ trajectory within each of the two 95\% contours. Thus, for these benchmark e-folding numbers, higher-order extrahilltop potentials yield a broader range of predictions consistent with current observational constraints than the $n=2$ case.\footnote{We note that the precise location of the trajectories near the observational contours can be sensitive to the approximate treatment of the end of inflation and the slow-roll approximation.}
The dependence of the predictions on $\alpha$ and the order $n$ of the lowest-order term can be understood from how they affect the slow-roll parameters and the horizon-exit point. For the choice $C_{l=0}=0$, writing the potential in Eq.~\eqref{3.5} as $V_{\text{eff}}^{(n)}(\theta_5)=V_0f_n(\theta_5)$, one obtains
\begin{align}
\varepsilon(\theta_5)=\frac{\alpha}{2}\left(\frac{f_n^\prime(\theta_5)}{f_n(\theta_5)}\right)^2, \quad \eta(\theta_5)=\alpha\frac{f_n^{\prime\prime}(\theta_5)}{f_n(\theta_5)}, \quad N=\frac{1}{\alpha}\int^{\theta_*}_{\theta_{\text{end}}}\frac{f_n(\theta_5)}{f_n^\prime(\theta_5)}d\theta_5, \label{4.6}
\end{align}
where primes denote $\theta_5$ derivatives. Note that $\alpha$ changes not only the slow-roll parameters and the resulting value of $\theta_{\text{end}}$, but also $\theta_*$ through the e-folding number. In the sufficiently small-$\alpha$ regime, the spectral index of the primordial scalar perturbation and the tensor-to-scalar ratio are expanded as
\begin{gather}
n_s=1-\frac{6}{4N+1}+\frac{4\sqrt{2}}{(4N+1)^2}p_n\sqrt{\alpha}+O(\alpha), \label{4.7} \\
r=\frac{16}{4N+1}+\frac{32\sqrt{2}}{3}p_n\left[\frac{1}{\sqrt{4N+1}}-\frac{1}{(4N+1)^2}\right]\sqrt{\alpha}+O(\alpha), \label{4.8}
\end{gather}
where $p_n$ is the subleading coefficient defined in Appendix~\hyperref[AppA]{A}. Therefore, as $\alpha\to0^+$ at fixed $N$, the predictions approach those of a linear potential, as in the quartic hilltop model considered in Fig.~\hyperref[Figure1]{1}. For large $N$, this gives $n_s\simeq 1-3/(2N)$ and $r\simeq 4/N$. The correction associated with the order of the lowest-order term affects $r$ more significantly than $n_s$, consistent with the behavior shown in Fig.~\hyperref[Figure2]{2}. These derivations, including the $\alpha$ dependence of $\theta_{\text{end}}$ and $\theta_*$, are given in Appendix~\hyperref[AppA]{A}.
\subsection{The bulk mass constraints from the scalar perturbation amplitude} \label{Sec4.2}
\vspace{-3mm}
In this section, we analyze the constraints on the bulk mass imposed by the cosmological observations. As shown in the previous section, the inflationary predictions of extrahilltop inflation models in the $n_s$~--~$r$ plane can be controlled by the parameter $\alpha$; in other words, the ratio of the effective four-dimensional gauge coupling $\tilde{g}_4$ to the compactification scale $M_c$ determines the prediction in the $n_s$~--~$r$ plane. On the other hand, the bulk mass $M_\varphi$ contributes to the potential energy scale $V_0$ in Eq.~\eqref{3.5} with the compactification scale. As discussed in Sec. \hyperref[Sec2]{2}, the scalar amplitude $A_s$ fixes the overall normalization $V_0$ of the potential for a given
$\alpha$ and $N$, evaluated at the horizon exit $\theta_5=\theta_*$, through Eq.~\eqref{2.4}:
\begin{align}
V_0\simeq\frac{12\pi^2M_P^6\tilde{g}_4^2A_s}{M_c^2}\frac{\left|f_n^\prime(\theta_5)\right|^2}{\left|f_n(\theta_5)\right|^3}\Bigg|_{\theta_5=\theta_*}. \label{4.9}
\end{align}
At this point, we recall that the energy scale of the potential $V_0$ in our model, corresponding to the left-hand side, is given by Eq.~\eqref{3.5}. Then, defining $\mathcal{D}(x) \equiv e^{-x}\left(1+x+x^2/3\right)$ for simplicity, the bulk mass is given by
\begin{align}
\frac{M_\varphi}{M_c}=\mathcal{D}^{-1}\left[\frac{16\pi^4\tilde{g}_4^2A_s\left|f_n^\prime(\theta_5)\right|^2}{\left|f_n(\theta_5)\right|^3}\bigg|_{\theta_5=\theta_*}\left(\frac{M_c}{M_P}\right)^{-6}\right], \label{4.10}
\end{align}
which is determined by the field at the horizon exit. Let $Y$ denote the argument of $\mathcal{D}^{-1}$ in Eq.~\eqref{4.10}. Since $\mathcal{D}(0)=1$, $\mathcal{D}(x)\to 0$ as $x\to\infty$, and $\mathcal{D}'(x)=-x(1+x)e^{-x}/3<0$ for $x>0$, a unique positive solution exists if and only if $0<Y<1$. The hierarchy in Eq.~\eqref{3.4} further requires $\mathcal{D}(M_5/M_c)<Y<\mathcal{D}(1)=7/(3e)$. The value of $A_s$ is the amplitude of the scalar power spectrum, determined to be $A_s\simeq2.10\times10^{-9}$ by CMB normalization from current constraints~\cite{Planck:2018jri,Balkenhol:2025wms}. Once the effective four-dimensional gauge coupling $\tilde{g}_4$ is fixed, Eq.~\eqref{4.1} maps the observationally allowed range of $\alpha$ onto a corresponding range of the compactification scale, $M_c/M_P=\tilde{g}_4/\sqrt{\alpha}$. Therefore, for $N=50$ and $60$, we evaluate Eq.~\eqref{4.10} using the corresponding horizon exit field value $\theta_*$ for each value of $\alpha$, and compare the resulting solutions with the observationally allowed range of $M_c/M_P$ for representative values of $\tilde{g}_4$.

\begin{figure}[t]
\centering
\includegraphics[width=120mm]{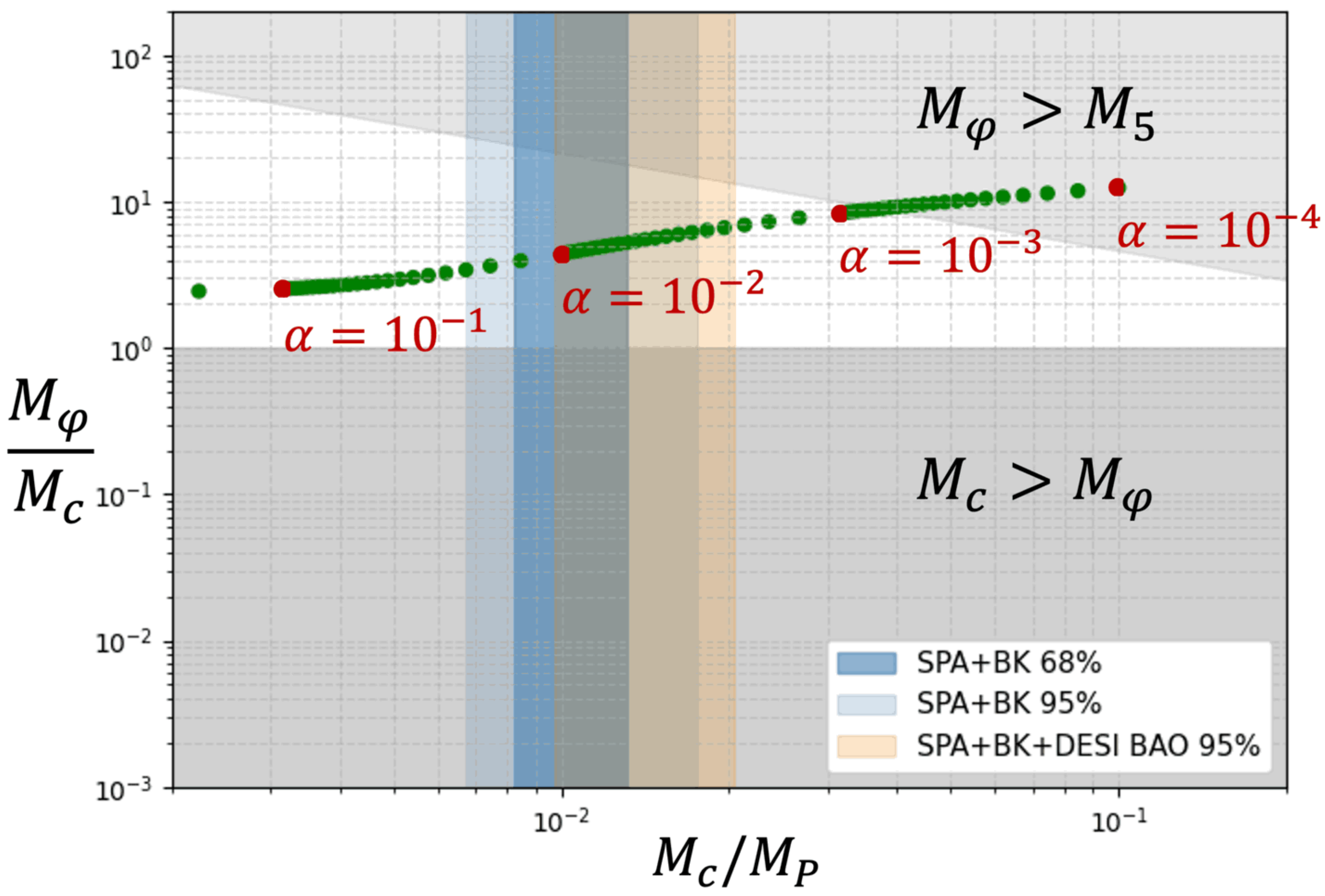}
\caption{The solutions of Eq.~\eqref{4.10} for the minimal $n=2$ extrahilltop inflation model with $\tilde{g}_4=10^{-3}$ for $N=60$ and $q=1$. The lower and upper gray regions correspond to $M_\varphi<M_c$ and $M_\varphi>M_5$. The blue and light-blue vertical bands denote the range of $M_c/M_P$ corresponding to the 68\% and 95\% SPA+BK contours, respectively. The orange band corresponds to the 95\% SPA+BK+DESI BAO contour.}
\label{Figure3}
\end{figure}
We first consider the benchmark value $\tilde{g}_4=10^{-3}$ in the minimal $n=2$ extrahilltop inflation. Fig.~\hyperref[Figure3]{3} shows the solutions of Eq.~\eqref{4.10} for $N=60$ and the corresponding observational bands in $M_c/M_P$. The gray regions are excluded by the theoretical requirement of our models in Eq.~\eqref{3.4}. Each vertical band is obtained by mapping the part of the model trajectory inside corresponding observational contours in the $n_s$~--~$r$ plane to $M_c/M_P=\tilde{g}_4/\sqrt{\alpha}$ for fixed $N$ and $\tilde{g}_4$. The bulk mass is consistent with both theoretical and observational constraints when the solution of Eq.~\eqref{4.10} lies outside both gray regions and within the observational band under consideration. For $\tilde{g}_4=10^{-3}$ and $N=60$, the 68\% and 95\% SPA+BK contours correspond approximately to $M_\varphi/M_c\simeq3.9$--$5.2$ and $3.4$--$6.2$, respectively. The 95\% SPA+BK+DESI BAO contour gives $M_\varphi/M_c\simeq4.3$--$6.8$ and shifts the allowed range toward larger bulk masses. This is because it favors a smaller $\alpha$, and hence a larger $M_c/M_P$ for fixed $\tilde{g}_4$.

\begin{figure}[t]
\centering
\begin{minipage}[b]{0.495\textwidth}
\centering
\includegraphics[width=\linewidth]{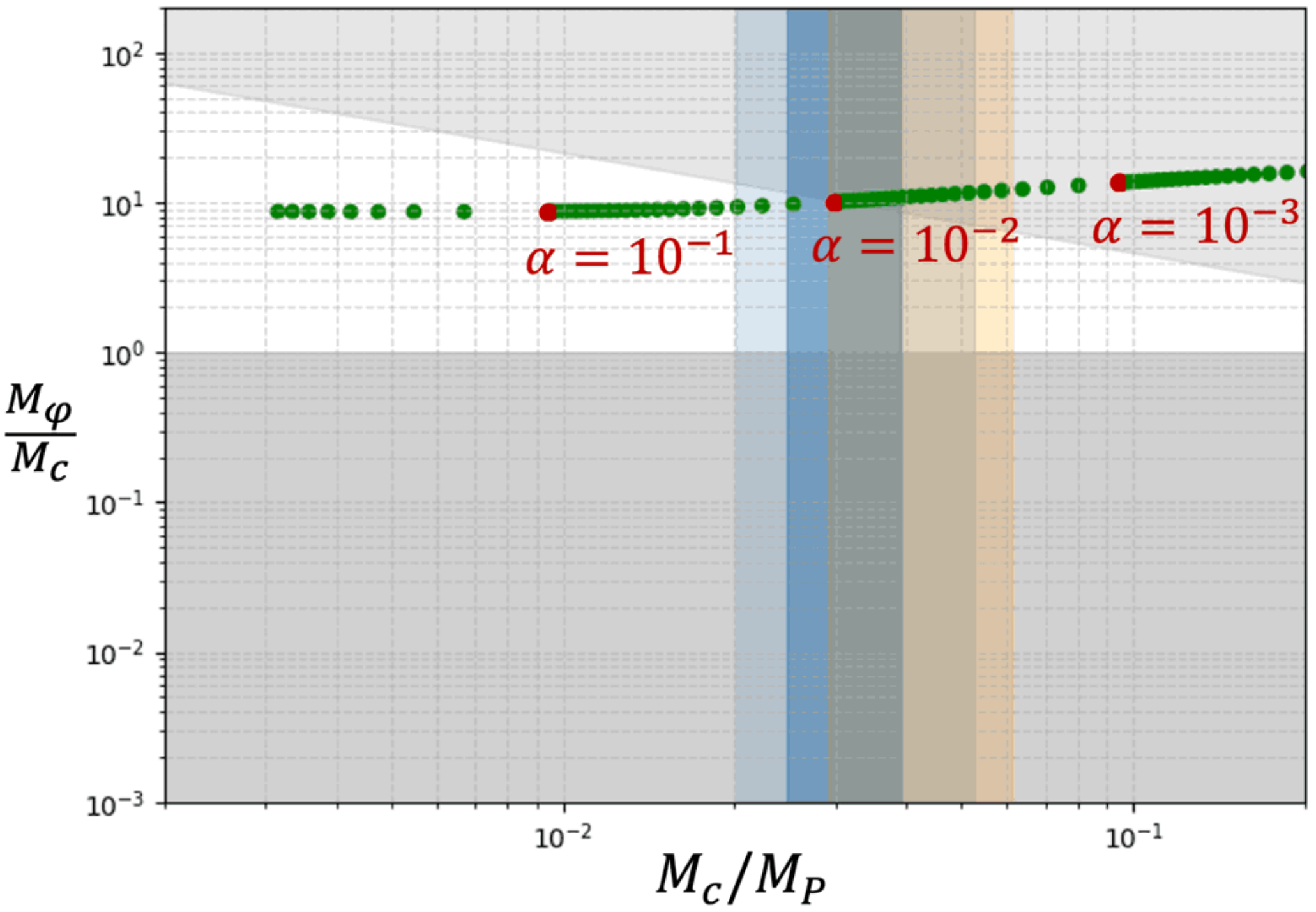}
\subcaption{The case of $\tilde{g}_4=3\times10^{-3}$}
\label{Figure4a}
\end{minipage}
\hfill
\begin{minipage}[b]{0.495\textwidth}
\centering
\includegraphics[width=\linewidth]{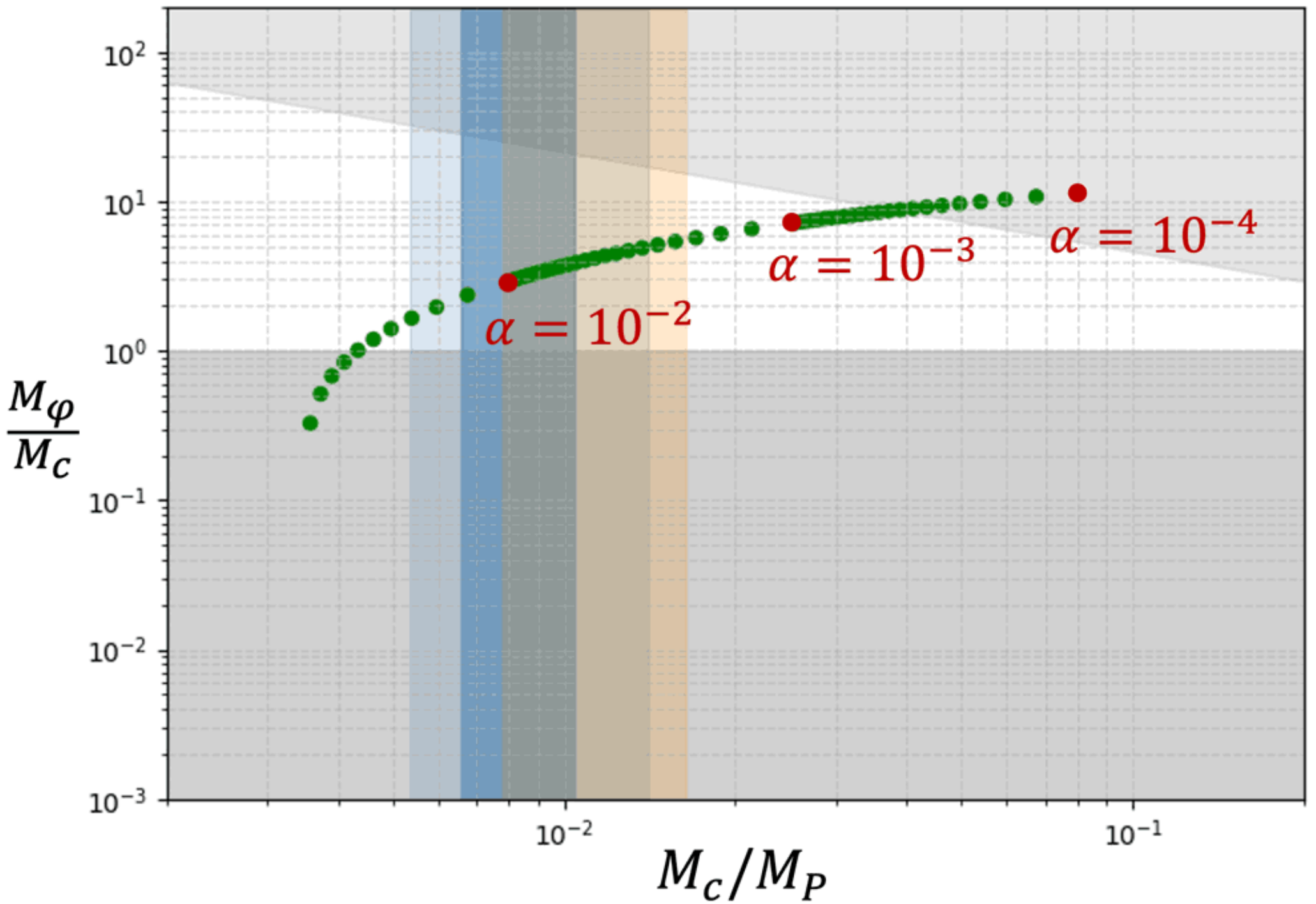}
\subcaption{The case of $\tilde{g}_4=8\times10^{-4}$}
\label{Figure4b}
\end{minipage} \\
\vspace{2mm}
\centering
\begin{minipage}[b]{0.495\textwidth}
\centering
\includegraphics[width=\linewidth]{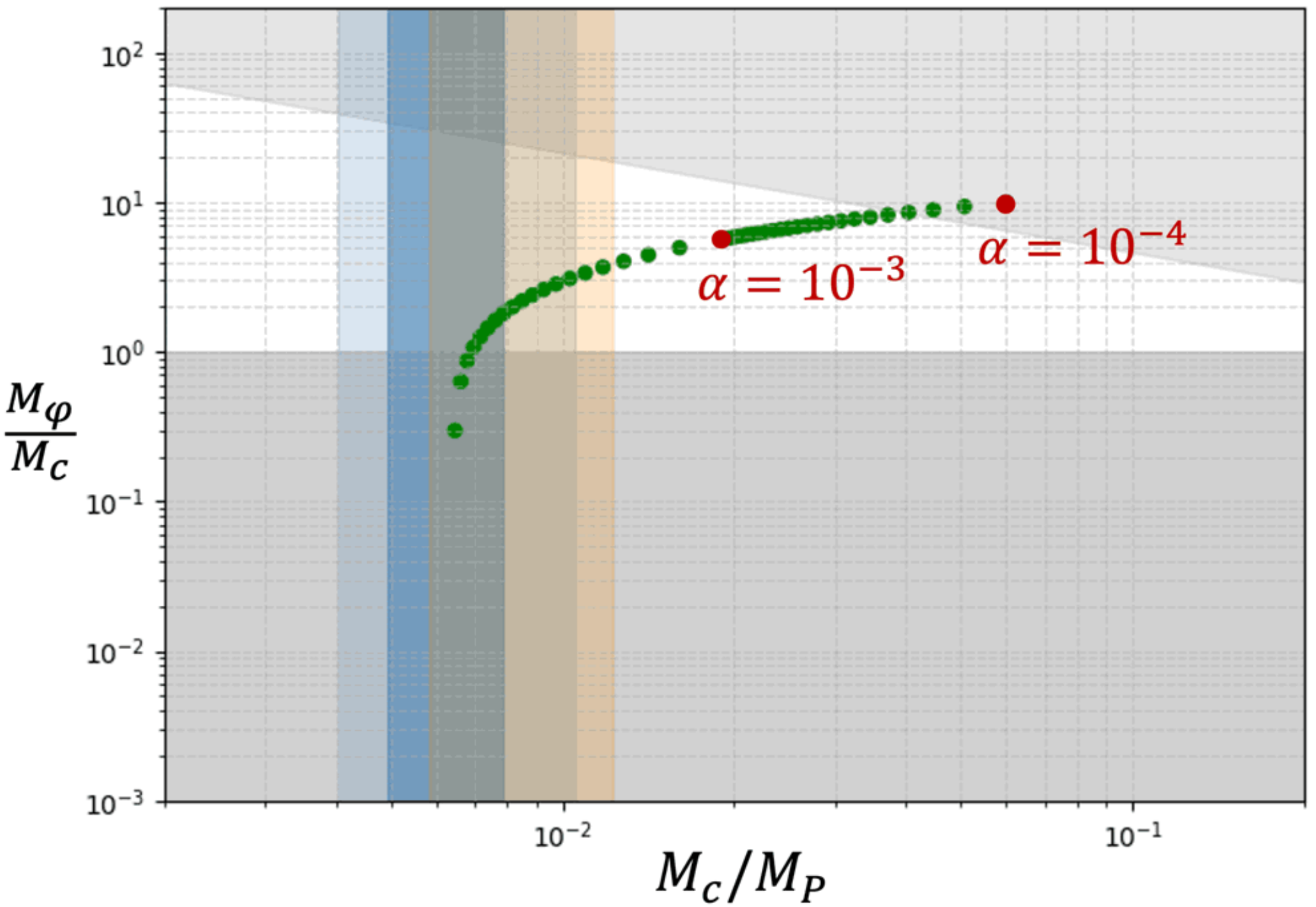}
\subcaption{The case of $\tilde{g}_4=6\times10^{-4}$}
\label{Figure4c}
\end{minipage}
\hfill
\begin{minipage}[b]{0.495\textwidth}
\centering
\includegraphics[width=\linewidth]{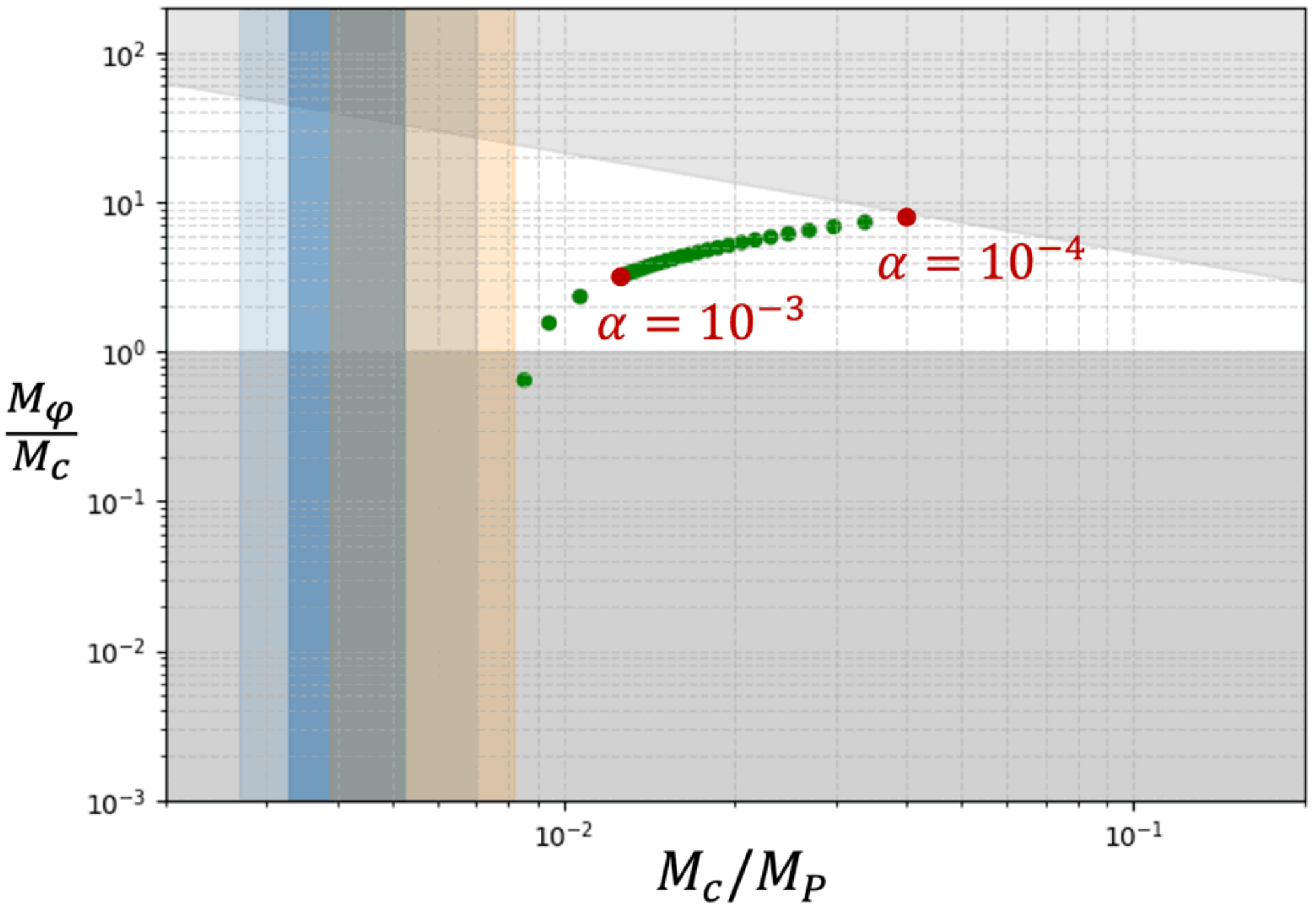}
\subcaption{The case of $\tilde{g}_4=4\times10^{-4}$}
\label{Figure4d}
\end{minipage}
\caption{The dependence of the solution of Eq.~\eqref{4.10} on the effective
four-dimensional gauge coupling $\tilde g_4$ for the minimal $n=2$
extrahilltop inflation model with $N=60$.}
\label{Figure4}
\end{figure}

For fixed $q=1$, the bulk mass constraint depends strongly on the effective four-dimensional gauge coupling $\tilde{g}_4$. Fig.~\hyperref[Figure4]{4} shows the minimal $n=2$ and $N=60$ solutions of Eq.~\eqref{4.10} for several representative values of $\tilde{g}_4$, and solutions allowed by both the theoretical and observational constraints move toward smaller $M_\varphi/M_c$ as $\tilde{g}_4$ decreases. For $\tilde{g}_4=3\times10^{-3}$, the allowed values of $M_\varphi/M_c$
are close to $10$. When the gauge coupling is further reduced to $\tilde{g}_4=4\times10^{-4}$, $Y$ exceeds unity throughout both $95\%$ bands, so Eq.~\eqref{4.10} has no positive solution within either band.

The same analysis can be extended to the higher-order extrahilltop models. Our numerical calculations show that the $n=3,~4$ cases do not simply broaden the allowed range of $\tilde{g}_4$ in both directions. For sufficiently large $\tilde{g}_4$, the solutions are excluded by the upper theoretical bound $M_\varphi<M_5$. Compared with the $n=2$ model, the $n=3$ and $4$ models extend the viable region toward smaller values of $\tilde{g}_4$ for $N=60$. In addition, for the same $\tilde{g}_4$, the observationally allowed region rises for higher-order extrahilltop models; in particular, for the $N=60$ solutions with $n=3$ and $4$, it increases up to $M_\varphi/M_c \simeq 10$ when $\tilde{g}_4 = 10^{-3}$. Our numerical scan also finds narrow regions in the $N=50$ predictions where the SPA+BK constraint allows higher-order models.

We make several comments on the scope and reliability of the approximation of the analytical results above. First, these results show that certain parameter choices yield solutions close to $M_\varphi\simeq M_c$. In this region, however, the suppression of higher-winding contributions by the damping factor $e^{-lM_\varphi/M_c}$ weakens, so that the $l=1$ leading prediction used to determine the observationally allowed range of $\alpha$ is no longer quantitatively reliable. We will therefore evaluate the dependence and reliability of the inflationary predictions against contributions of higher-winding numbers in Sec.~\hyperref[Sec5]{5}.

Second, within the parameter regions considered, observationally viable solutions can typically have a compactification scale $M_c\sim10^{-2}M_P\sim10^{16}\mathrm{GeV}$ across various cases, around or somewhat below the conventional GUT scale and comparable to the inflationary energy scale $V_*^{1/4}$, fixed by the CMB normalization at horizon exit. Some higher-order extrahilltop models with relatively small $\tilde g_4$ extend down to $M_c \sim 10^{-3}M_P$, indicating that the viable compactification scale is not fixed to a single value.

\begin{figure}[t]
\centering
\includegraphics[width=100mm]{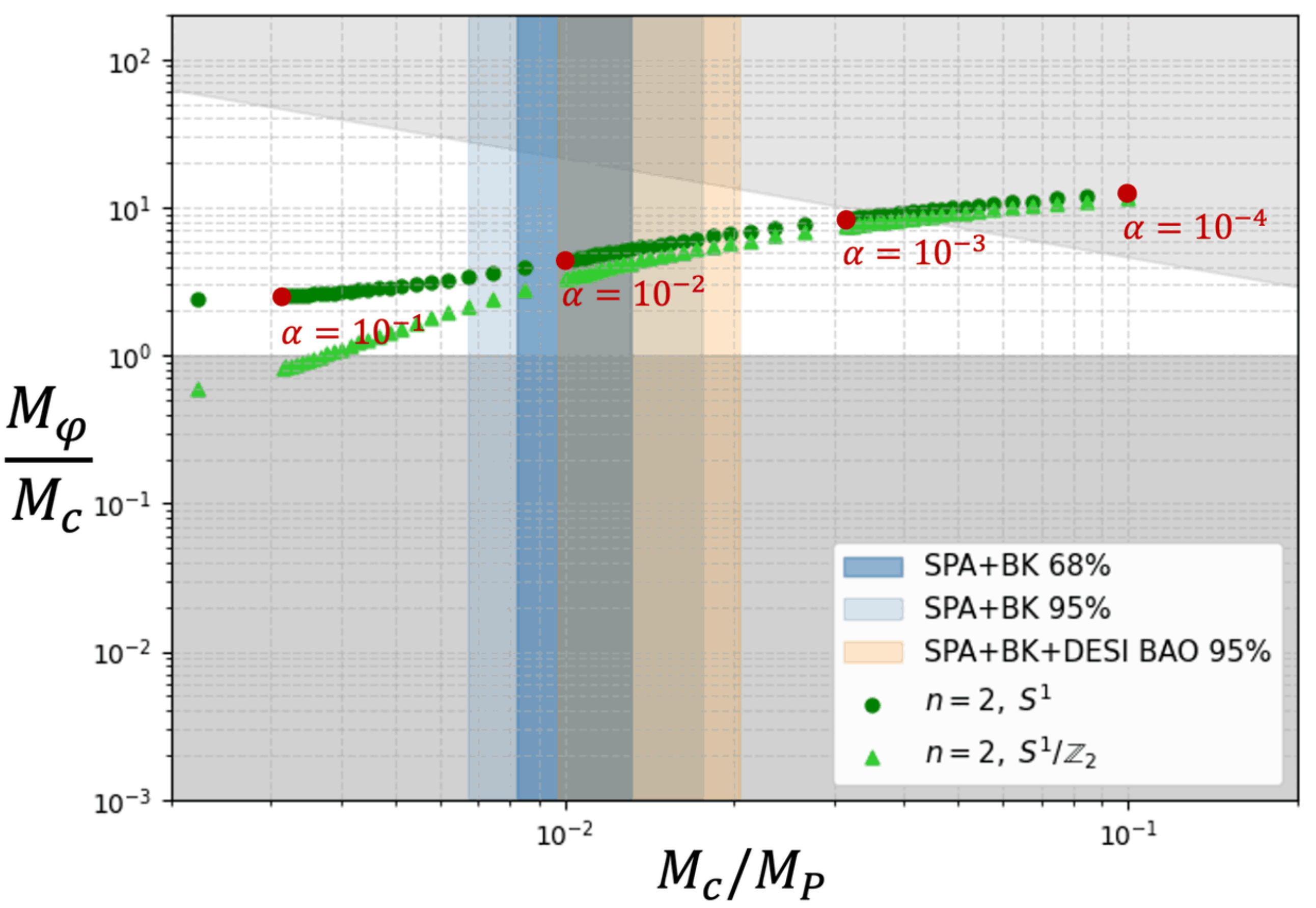}
\caption{The comparison of solutions of Eq.~\eqref{4.10} for the minimal $n=2$ extrahilltop model compactified on $S^1$ and $S^1/\mathbb{Z}_2$, with $\tilde g_4=10^{-3}$ and $N=60$. The upper gray region corresponds to $M_\varphi>M_5$ for both compactifications. The common upper bound in Eq.~\eqref{3.4} is conservative for the orbifold.}
\label{Figure5}
\end{figure}

Finally, we note that the bulk mass constraint obtained from Eq.~\eqref{4.10} is sensitive to the bulk matter content through the overall normalization of the effective potential. As discussed in Sec.~\hyperref[Sec4.1]{4.1}, different charge ratios from those minimal cases discussed above generally change both the global shape and the overall normalization of the effective potential, and can therefore lead to different trajectories in the $n_s$~--~$r$ plane as well as different constraints on bulk masses from the scalar amplitude $A_s$. On the other hand, if the charge ratios are unchanged and the multiplicities of all bulk matter fields are multiplied by a common integer, the trajectory in the $n_s$~--~$r$ plane remains unchanged. Still, the overall coefficient of the potential increases by that integer factor, and therefore affects the bulk-mass constraint through $A_s$. A simple example of this normalization effect is provided by the $S^1/\mathbb{Z}_2$ orbifold compactification. For the same bulk matter species and charge assignment, the conjugate boundary conditions halve the number of independent degrees of freedom of each bulk matter field relative to the $S^1$ case, and hence the overall coefficient of the potential is also reduced by one half. At fixed $M_c/M_P$, $\tilde{g}_4$, $q$, $N$, and $A_s$, this doubles the argument $Y$ of $\mathcal{D}^{-1}$ in Eq.~\eqref{4.10}. Since $\mathcal{D}$ is decreasing, the $S^1/\mathbb{Z}_2$ solution in Fig.~\hyperref[Figure5]{5} lies below the corresponding $S^1$ solution wherever both exist. In particular, this effect is significant near $M_\varphi\simeq M_c$, where the viable parameter region is further restricted. Conversely, increasing all field multiplicities by the same integer factor enhances the overall normalization of the potential and generally requires a larger bulk mass to reproduce the observed CMB amplitude. Thus, even when the functional form of the potential and its $n_s$~--~$r$ trajectory are unchanged, the scalar amplitude retains sensitivity to microscopic constructions that differ in the compactification topology or in an integer rescaling of the bulk matter content.

\section{Validity of the approximations and assumptions in extrahilltop inflation} \label{Sec5}
\vspace{-3mm}
For the choice $C_{l=0}=0$ analyzed in Sec.~\hyperref[Sec4]{4}, the construction of the extrahilltop potentials relies on the cancellation conditions in Eq.~\eqref{3.6}, together with the one-loop and leading-winding approximations of Eqs.~\eqref{3.2} and \eqref{3.3} and several assumptions: degenerate bulk masses and a stabilized compactification radius. In this section, we therefore assess the quantitative reliability of neglecting two-loop and higher-winding contributions, which are necessarily present. We also examine the sensitivity of the inflationary predictions to the effects of small bulk-mass splittings that deviate from degeneracy, and finally comment on the validity of the assumption of radion stabilization in our model.

To quantify the reliability of the approximations above, we consider a correction $\delta V^{(m)}\sim\mathcal{O}(\theta_5^{2m})~(m>0)$ to the leading potential $V_{\mathrm{eff}}^{(n)}(\theta_5)$. To see how this correction affects the inflationary predictions, we need to examine the magnitude of the correction relative to the leading field-dependent term. The potential including this correction near the flat maximum can be parametrized as
\begin{align}
V_{\mathrm{eff}}^{(n)}(\theta_5)+\delta V^{(m)}\propto 1+C_{2n}\theta_5^{2n}+\epsilon_{2m}\theta_5^{2m}=1+C_{2n}\theta_5^{2n}\left(1+\frac{\epsilon_{2m}}{C_{2n}}\theta_5^{-2(n-m)}\right), \label{5.1}
\end{align}
where $C_{2n}$ is the coefficient of the leading-order term and is negative as long as the conditions in Eq.~\eqref{3.6} are satisfied, and $\epsilon_{2m}$ is the signed coefficient of the correction in this normalization. We assess the impact of corrections in the interval $\theta_*\leq\theta_5\leq\theta_{\mathrm{end}}$ in two steps: (i) the restoration of lower-order terms for $1\leq m<n$ at $\theta_5\simeq\theta_*$, and (ii) the inclusion of the higher-order terms $(m\geq n)$. In the first step, we impose the analytical criterion for the corrections to remain subleading at horizon exit
\begin{align}
\left|\frac{\epsilon_{2m}}{C_{2n}}\right|\ll\theta_*^{2(n-m)}. \label{5.2}
\end{align}
In the second step, since the higher-order contributions to the potential become relatively significant at the end of inflation, the field values at the horizon exit and at the end of inflation shift through the slow-roll parameters and the e-folding number.

Let us now examine the quantitative reliability of the one-loop approximation against two-loop corrections in step (i). Assuming that gauge interactions dominate, we use $|\epsilon_{2m}|\sim\tilde{g}_4^2/(4\pi^2)$ as an order-of-magnitude estimate motivated by the two-loop calculation in Ref.~\cite{Hosotani:2007kn}. Substituting this estimate into Eq.~\eqref{5.2}, we find that $\tilde{g}_4\ll2\pi\sqrt{\left|C_{2n}\right|}\theta_*^{n-m}$. In our numerical calculations, $\theta_*$ ranges from $\mathcal{O}(10^{-1})$ to $\mathcal{O}(1)$ for the minimal $n=2,~3,$ and $4$ extrahilltop models. For $q=1$, the corresponding coefficients are $C_4=-1/6,~C_6=-1/20,$ and $C_8=-1/70$, respectively. Under this estimate, Eq.~\eqref{5.2} is well satisfied for $\tilde{g}_4\sim10^{-3}$ in all three models. However, $C_{2n}$ in higher-order extrahilltop potentials can be $\mathcal{O}(10^{-3})$, and the two-loop effect may be non-negligible. Thus, when examining the function in Eq.~\eqref{4.10} for the bulk mass over an $\alpha$ range consistent with the observations, we should investigate whether any parameter regions are consistent with smaller values of $\tilde{g}_4$.

The exponential damping factor in Eq.~\eqref{3.2} suppresses the higher-winding contributions when $M_\varphi>M_c$, but they cannot be ignored when the bulk mass and the compactification scale are comparable, as the observations allow. Corrections for $l\geq2$ appear as $\cos(lq_\varphi\theta_5)$ in Eq.~\eqref{3.2}; the lower-order terms in their expansion are canceled by conditions in Eq.~\eqref{3.6} for $l=1$ as follows:
\begin{align}
\sum_\varphi n_\varphi(lq_\varphi)^{2k}=l^{2k}\sum_\varphi n_\varphi q_\varphi^{2k}=0. \label{5.3}
\end{align}
Fortunately, higher-winding contributions therefore do not lead to lower-order terms corresponding to step (i), as long as the degeneracy of the bulk mass is preserved.

\begin{figure}[t]
\centering
\begin{minipage}[t]{0.495\textwidth}
\centering
\includegraphics[width=\linewidth]{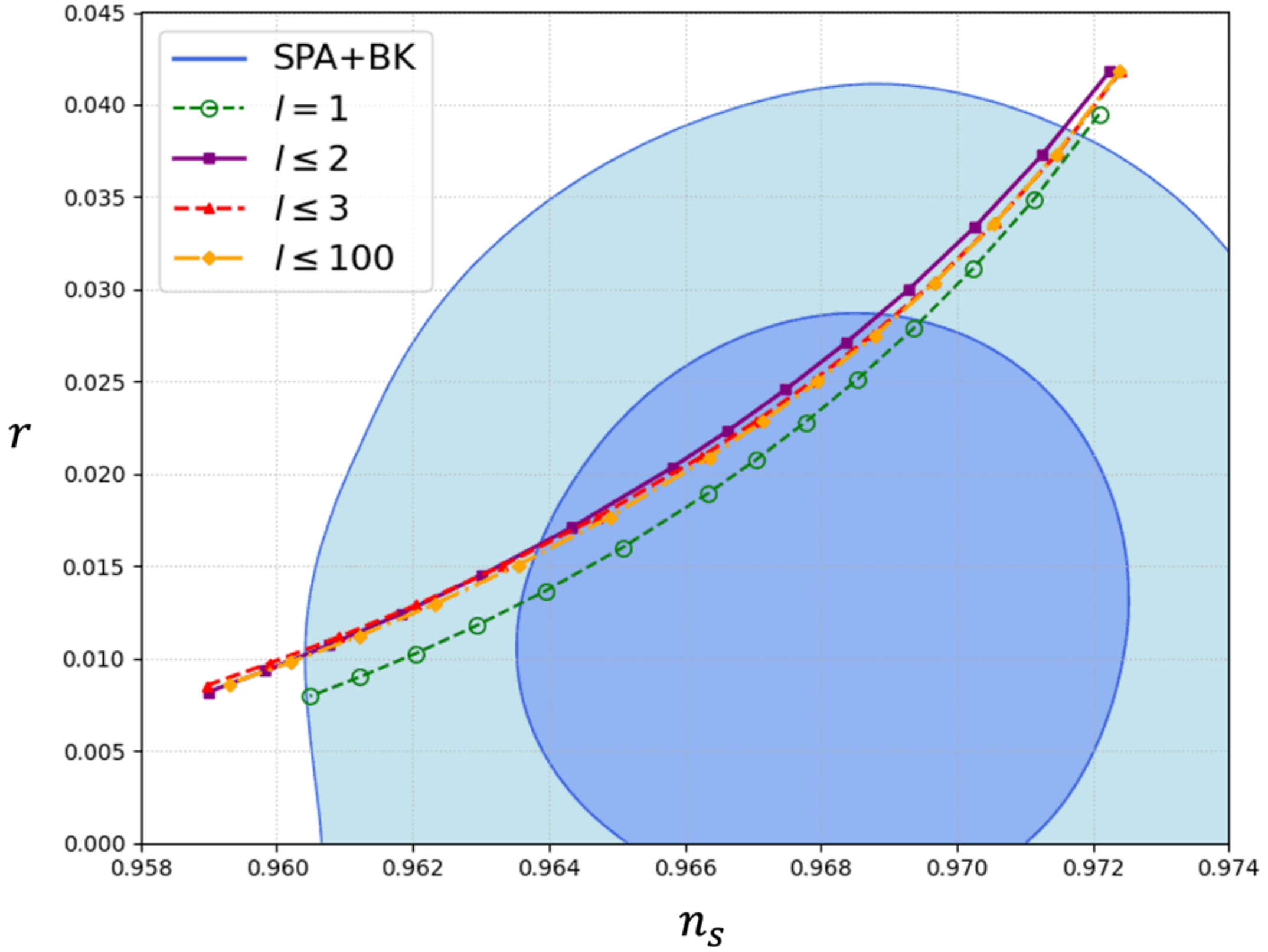}
\caption{The dependence of the minimal $n=2$ extrahilltop inflation predictions on higher-winding contributions for $M_\varphi/M_c=1$ and $N=60$.}
\label{Figure6}
\end{minipage}
\hfill
\begin{minipage}[t]{0.495\textwidth}
\centering
\includegraphics[width=\linewidth]{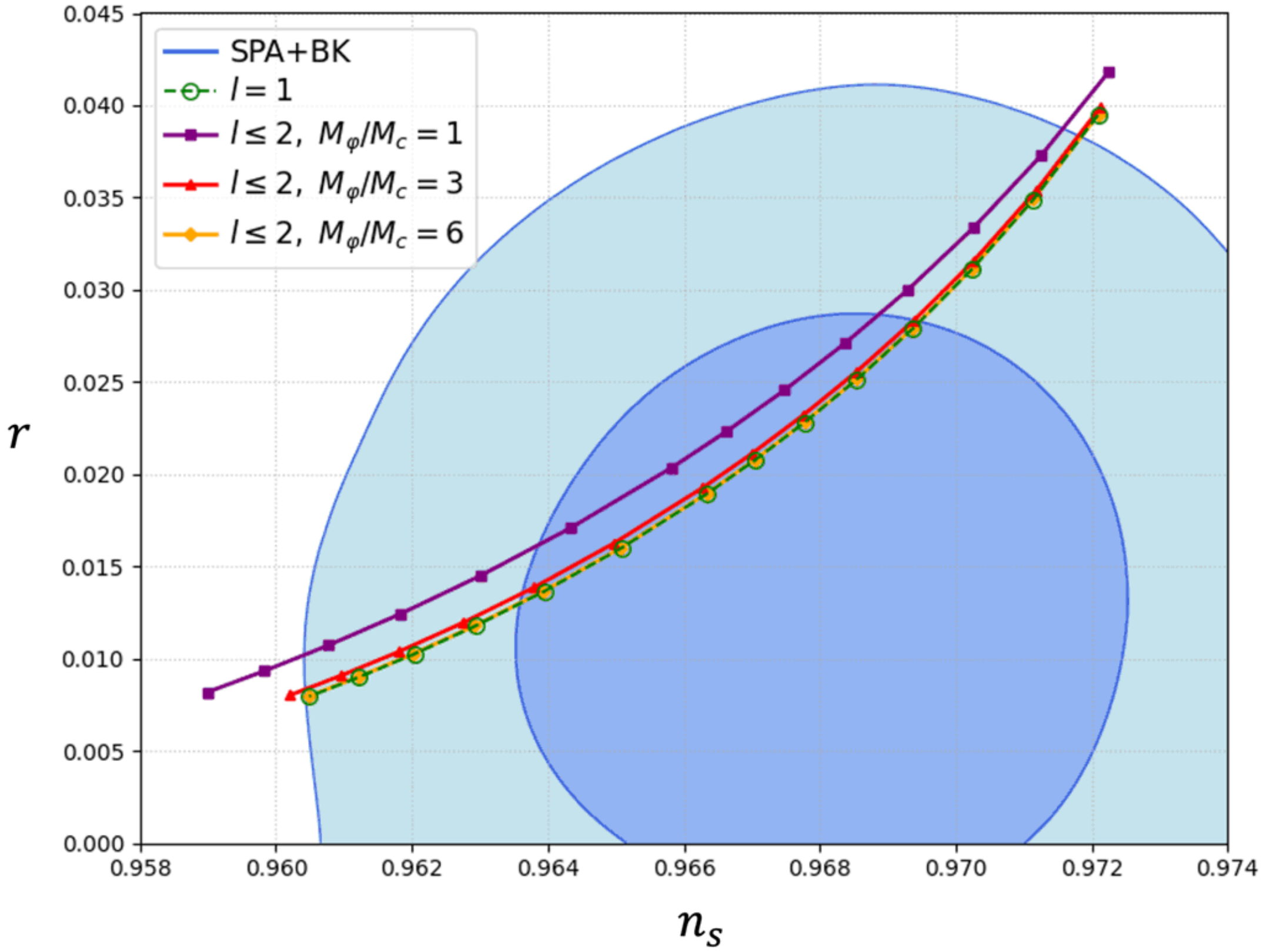}
\caption{The dependence of the higher-winding correction on the bulk mass for the minimal $n=2$ extrahilltop inflation model with $N=60$.}
\label{Figure7}
\end{minipage}
\end{figure}

On the other hand, in step (ii), they can be added as the lowest-order term and higher-order terms and shift the inflationary predictions even though they do not regenerate the canceled lower-order terms. Fig.~\hyperref[Figure6]{6} shows the predictions for $M_\varphi/M_c=1$ obtained by successively summing the winding modes up to $l=1,~2,~3,~$ and $100$ in $0.003\leq\alpha\leq0.022$ at $N=60$. At fixed $\alpha$, adding the $l=2$ contribution increases $r$ throughout the range shown, while the sign of the shift in $n_s$ depends on $\alpha$. The predictions then converge rapidly as higher winding modes are included, with $l=3$ and $l=100$ results being nearly indistinguishable. Also, the size of this correction strongly depends on the bulk mass. As shown in Fig.~\hyperref[Figure7]{7}, the deviation from the leading $l=1$ result is clearly visible for $M_\varphi/M_c=1$, becomes smaller for $M_\varphi/M_c=3$, and is almost imperceptible for $M_\varphi/M_c=6$. Therefore, the leading-winding approximation is reliable for the minimal $n=2$ model with $M_\varphi/M_c=3$ and $6$ in the parameter range examined here, while higher-winding corrections become relevant near $M_\varphi\simeq M_c$. Nevertheless, even in this limiting region, the winding expansion rapidly converges.

We next examine the sensitivity of the inflationary predictions to the assumption of degenerate bulk masses. In step (i), we consider that a bulk mass $M_\varphi$ is $\Delta M_\varphi$ larger than the other bulk mass $M$. Let $\delta_\varphi\equiv\Delta M_\varphi/M_c>0$ denote the ratio of the bulk mass difference to the compactification scale. In the minimal $n=2$ model, we write $\delta_\varphi=\delta_\psi$ when the fermions are heavier than the scalar and $\delta_\varphi=\delta_\phi$ when the scalar is heavier than the fermions. The potential is written as:
\begin{align}
V_{\mathrm{eff}}^{(n)}(\theta_5)&=V_0\sum_\varphi n_\varphi\omega_\varphi(x, \delta_\varphi)\cos\left(q_\varphi\theta_5\right), \label{5.4}
\end{align}
where we define the ratio of the reference bulk mass and the compactification scale as $x\equiv M/M_c>0$ and the function related to the bulk mass difference as 
\begin{align}
\omega_\varphi(x, \delta_\varphi)\equiv\frac{\mathcal{D}(x+\delta_\varphi)}{\mathcal{D}(x)}=e^{-\delta_\varphi}\frac{(x+\delta_\varphi)^2+3(x+\delta_\varphi)+3}{x^2+3x+3}. \label{5.5}
\end{align}
As a result, this potential can be expanded as follows:
\begin{align}
V_{\mathrm{eff}}^{(n)}(\theta_5)=V_0\left[\sum_\varphi n_\varphi\omega_\varphi+\sum^{n-1}_{m=1}\frac{(-1)^m}{(2m)!}\sum_\varphi n_\varphi(\omega_\varphi-1)q_\varphi^{2m}\theta_5^{2m}+\frac{(-1)^n}{(2n)!}\sum_\varphi n_\varphi\omega_\varphi q_\varphi^{2n}\theta_5^{2n}+\mathcal{O}(\theta_5^{2n+2})\right]. \label{5.6}
\end{align}
As shown in the equation above, if the mass is not degenerate, the lower-order terms will reappear even if the cancellation condition in Eq.~\eqref{3.6} is satisfied. However, in addition to the condition for the restored lower-order terms to remain subleading in Eq.~\eqref{5.2}, we must also consider that the coefficients of $\theta_5^{2n}$ and the lowest-order nonzero term restored by the mass splitting must remain negative. Thus, the conditions under which inflationary predictions in our model are robust for non-degenerate bulk masses are
\begin{align}
\frac{(2n)!\left|\sum_\varphi n_\varphi(\omega_\varphi-1)q_\varphi^{2m}\right|}{(2m)!\left|\sum_\varphi n_\varphi\omega_\varphi q_\varphi^{2n}\right|}\ll\theta_*^{2(n-m)},\quad \frac{(-1)^n}{(2n)!}\sum_\varphi n_\varphi\omega_\varphi q_\varphi^{2n}<0,\quad \frac{(-1)^m}{(2m)!}\sum_\varphi n_\varphi(\omega_\varphi-1)q_\varphi^{2m}<0. \label{5.7}
\end{align}
The first inequality applies to every $1\leq m<n$. In the last inequality, $m$ denotes the smallest such integer for which the coefficient of $\theta_5^{2m}$ in Eq.~\eqref{5.6} is nonzero. If no lower-order term is restored, the last inequality does not apply.

Based on the three conditions listed above, we can determine an upper bound on $\delta_\varphi$ such that the prediction remains essentially unchanged when $0<\delta_\varphi<1$. For instance, in the minimal $n=2$ case, we denote the functions $\omega_\varphi$ of Dirac fermions and complex scalars by $\omega_f$ and $\omega_s$, respectively; the potential is expanded as\footnote{The mass splitting also modifies the overall normalization of the potential and hence the value of $x$ given by Eq.~\eqref{4.10}. As discussed in Sec.~\hyperref[Sec4.2]{4.2}, a larger (smaller) energy scale generally corresponds to a larger (smaller) allowed value of $x$. This shift, however, is negligible for the small mass splittings satisfying the conditions in Eq.~\eqref{5.7}.}
\begin{align}
V_{\mathrm{eff}}^{(2)}(\theta_5)=V_0\left[8\omega_f-2\omega_s+4q^2\left(\omega_s-\omega_f\right)\theta_5^2+\frac{q^4}{3}\left(\omega_f-4\omega_s\right)\theta_5^4+\cdots\right]. \label{5.8}
\end{align}
In accordance with the conditions in Eq.~\eqref{5.7}, the conditions of the function related to the bulk mass difference in the minimal $n=2$ case are given by
\begin{align}
\frac{12\left|\omega_s-\omega_f\right|}{q^2\left|\omega_f-4\omega_s\right|}\ll\theta_*^2,\quad \omega_f-4\omega_s<0,\quad \omega_s-\omega_f<0. \label{5.9}
\end{align}

In our models, for $q=1$, the specific mass-splitting boundary that allows the bulk masses of matter fields to be non-degenerate depends on the ratio of their magnitudes. If the complex scalar of charge $\pm2q$ is heavier than each of the two Dirac fermions of charge $q$, we have $\omega_f=1$ and $\omega_s=\omega(x,\delta_\phi)$. The conditions in Eq.~\eqref{5.9} then become
\begin{align}
\frac{12\left|\omega(x,\delta_\phi)-1\right|}{\left|1-4\omega(x,\delta_\phi)\right|}\ll\theta_*^2, \quad 1-4\omega(x,\delta_\phi)<0,\quad \omega(x,\delta_\phi)-1<0. \label{5.10}
\end{align}
Since we have $0<\omega_\varphi<1$ for $\delta_\varphi>0$, the condition that the term of the lowest order be negative is automatically satisfied. The first and second conditions therefore determine the upper bound on the mass splitting. In our numerical calculations, we find that, as $x$ decreases, the upper bound on the mass splitting $\delta_\phi$ becomes tighter. This is because, as shown in Fig.~\hyperref[Figure3]{3}, $\alpha$ increases as $x$ decreases, and the inflationary regime approaches the flat hilltop where the restored quadratic term can become dominant. Especially, for the minimal $n=2$ model with $N=60$, in the range of $\alpha$ values that yield the allowed prediction for the SPA+BK constraint, from $\Delta M_\phi/M_c\sim\mathcal{O}(10^{-1})$ on, the restored quadratic term can no longer be neglected. Thus, the contribution of the quadratic term is sufficiently suppressed if $\Delta M_\phi/M_c\lesssim 2\times 10^{-2}$. On the other hand, for the SPA+BK+DESI BAO constraint, the predictions are allowed within a smaller range of $\alpha$ values. They are relatively robust due to the requirement that the bulk masses are degenerate at approximately $\Delta M_\phi/M_c\lesssim3\times10^{-2}$. These restrictions also satisfy the second condition, and in the minimal $n=2$ model, the conditions for lower-order terms largely determine the upper bound.

\begin{figure}[t]
\centering
\includegraphics[width=120mm]{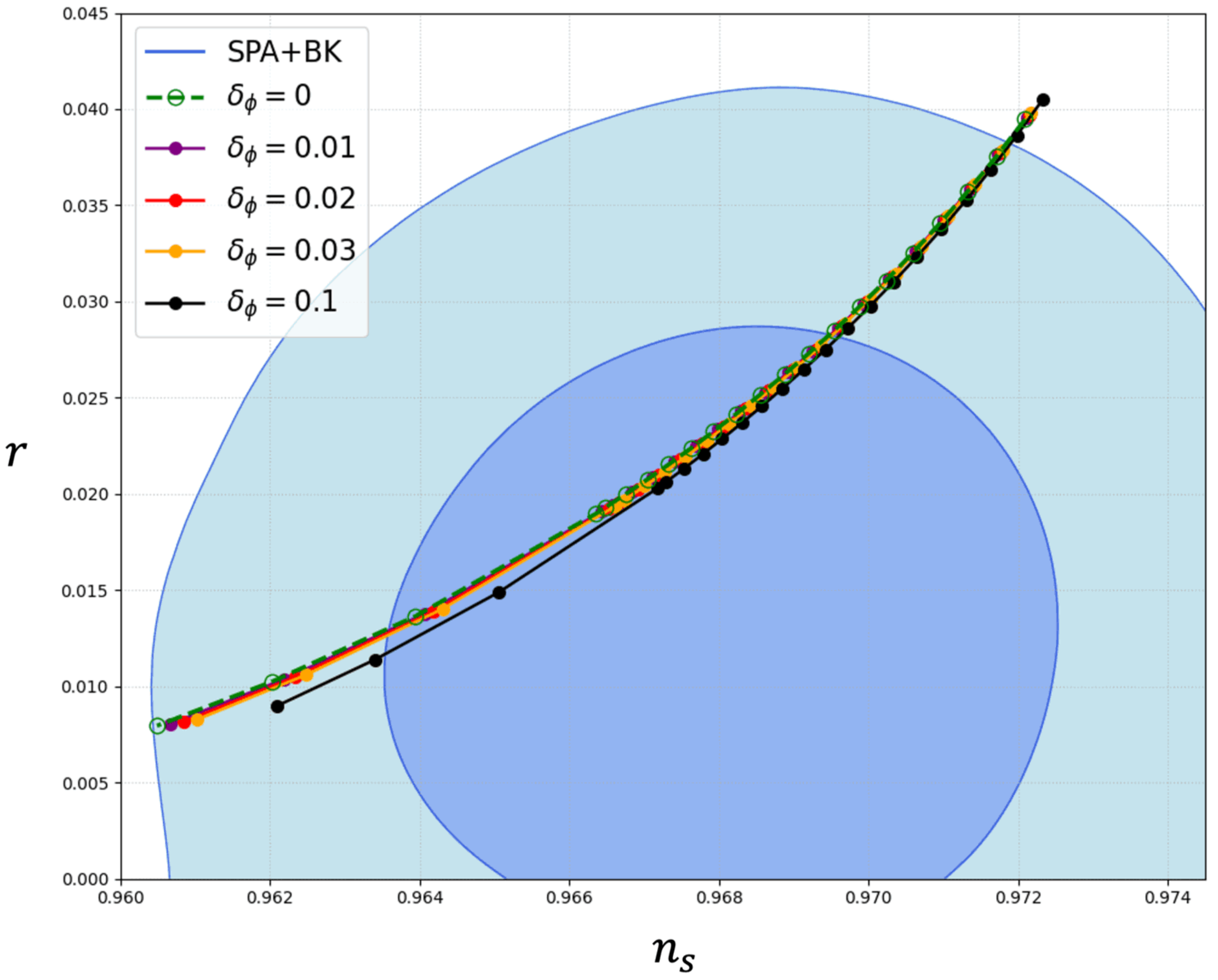}
\caption{Predictions for $n_s$ and $r$ in the minimal $n=2$ extrahilltop inflation model at $N=60$ for different values of the scalar mass splitting $\delta_\phi=\Delta M_\phi/M_c$, with $0.003\leq\alpha\leq0.022$.}
\label{Figure8}
\end{figure}

In step (ii), we also numerically evaluate the inflationary predictions using the full non-degenerate potential to account for the contributions to the coefficients of the leading and higher-order terms. As shown in Fig.~\hyperref[Figure8]{8}, mass splittings of order $\mathcal{O}(10^{-2})$ produce small shifts in $n_s$ and $r$ for the benchmarks shown. For $\delta_\phi=0.1$, both $n_s$ and $r$ increase at fixed $\alpha$ throughout the range shown. Thus, within the mass-splitting regime where the contributions of a restored quadratic term are sufficiently suppressed, the predictions of the full non-degenerate potential do not shift significantly, e.g., at $\mathcal{O}(10^{-4})$.

Conversely, we can consider that two Dirac fermions are heavier than a complex scalar; we have $\omega_f=\omega(x,\delta_\psi)<1$ and $\omega_s=1$. In this case, the conditions in Eq.~\eqref{5.9} are given by
\begin{align}
\frac{12\left|1-\omega(x,\delta_\psi)\right|}{\left|\omega(x,\delta_\psi)-4\right|}\ll\theta_*^2, \quad \omega(x,\delta_\psi)-4<0, \quad 1-\omega(x,\delta_\psi)<0. \label{5.11}
\end{align}
However, since the last condition cannot be satisfied, the restored quadratic term is positive, and the flat maximum at $\theta_5=0$ becomes a local minimum. For $0<\omega_f<1$, two maxima occur at $q\theta_5=\pm\arccos\omega_f$ within one period. Inflation near these displaced maxima would require a separate analysis.\footnote{This asymmetric dependence on the mass hierarchy can be reversed by imposing anti-periodic boundary conditions and choosing the matter content accordingly, provided the $l=1$ contribution is sufficiently leading. For example, consider the $n=2$ matter content of Ref.~\cite{Kojima:2022fgo}, with eight complex scalars of charge $q$ and one Dirac fermion of charge $2q$ on $S^1$. Imposing a common anti-periodic boundary condition $\eta_\varphi=1/2$ then interchanges $\omega_f$ and $\omega_s$ in Eq.~\eqref{5.8} up to an overall factor of two in the leading-winding approximation. The restored quadratic term is therefore negative when the fermion is heavier than the scalars and yields local minima on previously flat maxima when the scalars are heavier than the fermion.} In this way, more generally, the quantitative bound on the mass splitting depends on the splitting pattern, charge ratios, and bulk matter content through Eq.~\eqref{5.7}. Certainly, higher-order extrahilltop inflation models, such as those with $n=3$ or $4$, allow for a wider variety of non-degenerate bulk mass patterns. A more systematic classification of these possibilities, and the impact of the resulting inflationary predictions, is left for future work.

Finally, we comment on the validity of the assumption of radion stabilization adopted throughout this work. For this approximation to remain valid during inflation, the stabilized radion should be sufficiently heavier than the inflationary Hubble scale $H_{\mathrm{inf}}$, and the deviation of the radion from its stabilized value induced by the inflaton should remain small. In addition, any radion oscillation at the onset of inflation is required to account for only a negligible fraction of the total energy density. We further require that the radius of the extra dimension vary negligibly over a Hubble time and that the compactification scale vary adiabatically on the typical KK time scale. Defining $H_R\equiv\dot{R}(t)/R(t)$, we express these conditions as:
\begin{align}
\left|H_R\right|\ll H_{\mathrm{inf}}, \qquad \left|\frac{H_R}{M_c}\right|\ll1. \label{5.12}
\end{align}
Under these assumptions, the extra-dimensional radius can be treated as constant during inflation, consistent with the four-dimensional treatment adopted above. This approximation is also consistent with the conventional treatment of extranatural inflation, where the stabilized extra dimension is cosmologically negligible during inflation~\cite{Arkani-Hamed:2003xts}. For a discussion of the effects of radion dynamics on inflation, see Ref.~\cite{Fairbairn:2003yx}.
\section{Inflationary predictions of the extrahilltop inflation model with the observed vacuum energy} \label{Sec6}
\vspace{-3mm}
As discussed in Sec.~\hyperref[Sec3]{3}, we consider the second choice for the field-independent contribution, in which $C_{l=0}$ is fixed so that the potential minimum itself reproduces the observed cosmological constant after inflation. We therefore impose the following condition:
\begin{align}
V_{\mathrm{eff}, \Lambda}^{(n)}\left(\frac{(2p+1)\pi}{q}\right)=\rho_{\Lambda,\mathrm{obs}} \qquad \left(p\in\mathbb{Z}\right), \label{6.1}
\end{align}
where $V_{\mathrm{eff}, \Lambda}^{(n)}$ denotes the extrahilltop potentials with $C_{l=0}$ fixed by this condition, and $\rho_{\Lambda,\mathrm{obs}}$ denotes the vacuum energy corresponding to the observed cosmological constant.\footnote{This condition does not provide a dynamical explanation for the smallness of the observed cosmological constant and should not be regarded as a solution to the cosmological constant problem~\cite{Weinberg:1988cp,SolaPeracaula:2022hpd}.}

Under the conditions described above, the field-independent contribution shifts the effective potential by an appropriate constant. For instance, the field-dependent part of the minimal $n=2$ extrahilltop potential in Eq.~\eqref{3.7} has the minimum $-10V_0$ at $\theta_5=(2p+1)\pi/q$. Eq.~\eqref{6.1} therefore fixes $C_{l=0}=10V_0+\rho_{\Lambda,\mathrm{obs}}\simeq10V_0$. Because the cosmological constant in our Universe is nearly zero, $\Lambda\sim(10^{-33}\mathrm{eV})^2$, we neglected the associated $\rho_{\Lambda,\mathrm{obs}}\approx\Lambda M_P^2\sim10^{-47}(\mathrm{GeV})^4$ compared with the inflationary energy scale. The corresponding minimal $n=2$ extrahilltop potential is
\begin{align}
V^{(2)}_{\mathrm{eff}, \Lambda}(\theta_5)=V_0\left(8\cos(q\theta_5)-2\cos(2q\theta_5)+10\right), \label{6.2}
\end{align}
With this choice of the field-independent contribution, the potential in Eq.~\eqref{6.2} also reproduces the vacuum-energy normalization of the corresponding multi-natural inflation model in Ref.~\cite{Czerny:2014wza}, up to the negligible observed cosmological constant. Similarly, the minimal $n=3$ and $n=4$ extrahilltop potentials obtained from Eqs.~\eqref{4.3} and \eqref{4.5} are given by
\begin{gather}
V^{(3)}_{\mathrm{eff}, \Lambda}(\theta_5)=V_0\left(60\cos(q\theta_5)-24\cos(2q\theta_5)+4\cos(3q\theta_5)+88\right), \label{6.3} \\
V^{(4)}_{\mathrm{eff}, \Lambda}(\theta_5)=V_0\left(112\cos(q\theta_5)-56\cos(2q\theta_5)+16\cos(3q\theta_5)-2\cos(4q\theta_5)+186\right). \label{6.4}
\end{gather}
The field-independent contribution shifts the entire potential and therefore modifies the slow-roll dynamics by changing the ratios $V^\prime/V$ and $V^{\prime\prime}/V$. For a given potential shape and horizon-exit point, the CMB normalization then fixes the overall scale $V_0$ through Eq.~\eqref{2.4}.

The choice of the field-independent contribution is also relevant to the post-inflationary dynamics. For the choice $C_{l=0}=0$ analyzed in Secs.~\hyperref[Sec4]{4} and \hyperref[Sec5]{5}, an additional mechanism is required to lift the negative minima to reproduce the observed vacuum energy. This could be realized, for instance, by an additional scalar sector whose contribution is negligible during inflation but changes after inflation. The reheating history may then depend on the dynamics of this sector. In contrast, for the potentials satisfying Eq.~\eqref{6.1}, we can investigate the reheating history without assuming such a mechanism. We therefore determine the e-folding number $N$ for given reheating conditions and evaluate the corresponding inflationary predictions.

To determine the e-folding number $N$, we characterize the reheating history by the effective equation of state and the reheating temperature, following Ref.~\cite{Dai:2014jja}. Since the potentials in Eqs.~\eqref{6.2}--\eqref{6.4} are approximately quadratic around their minima, coherent oscillations of the inflaton behave like nonrelativistic matter on average~\cite{Turner:1983he}. We therefore assume an equation of state during reheating, $\overline{w}_{\mathrm{re}}=0$, i.e., matter-like. The e-folding number during reheating is then given by
\begin{align}
N_{\mathrm{re}}\equiv\ln\frac{a_{\mathrm{re}}}{a_{\mathrm{end}}}=\frac{1}{3(1+\overline{w}_{\mathrm{re}})}\ln\frac{\rho_{\mathrm{end}}}{\rho_{\mathrm{re}}}, \label{6.5}
\end{align}
where the subscripts $\mathrm{end}$ and $\mathrm{re}$ denote the end of inflation and the end of reheating, respectively. Assuming entropy conservation after reheating, we obtain
\begin{align}
N=\ln\frac{a_0H_*}{k_*}-N_{\mathrm{re}}+\ln\frac{T_0}{T_{\mathrm{re}}}+\frac{1}{3}\ln\frac{g_{s,0}}{g_{s,\mathrm{re}}}, \label{6.6}
\end{align}
where the subscript $0$ denotes the present epoch, $H_*$ is the Hubble parameter at horizon exit, and $g_s$ denotes the effective number of relativistic degrees of freedom associated with entropy. For a trial value of $N$, we determine $\theta_*$ using Eq.~\eqref{2.2}, with the end of inflation approximated by $\varepsilon(\theta_{\mathrm{end}})=1$, and fix $V_0$ through Eq.~\eqref{2.4}, as in Sec.~\hyperref[Sec4.2]{4.2}. For a canonical inflaton dominating the energy density, $\rho_{\mathrm{end}}=3V_{\mathrm{end}}/2$ at $\varepsilon_H=1$. Evaluating the potential at the approximate end point defined above, we estimate $\rho_{\mathrm{end}}\simeq 3V^{(n)}_{\mathrm{eff},\Lambda}(\theta_{\mathrm{end}})/2$, while the energy density at the end of reheating is given by $\rho_{\mathrm{re}}=\pi^2g_{\mathrm{re}}T_{\mathrm{re}}^4/30$, where $g_{\mathrm{re}}$ denotes the effective number of relativistic degrees of freedom associated with energy density. We consider instantaneous reheating ($\rho_{\mathrm{re}}=\rho_{\mathrm{end}}$) and three representative values of the reheating temperature, $T_{\mathrm{re}}=10^{12},~10^2\,\mathrm{GeV},$ and $5\,\mathrm{MeV}$. These values correspond to high-temperature reheating, reheating around the electroweak scale, and reheating near the lower bound imposed by Big Bang nucleosynthesis~\cite{deSalas:2015glj,Barbieri:2025moq}, respectively.\footnote{In the scenario of Ref.~\cite{Barbieri:2025moq}, $T_{\mathrm{RH}}$ parametrizes the scalar decay rate through $\Gamma_\phi=3H(T_{\mathrm{RH}})$. The $95\%$ lower limit on $T_{\mathrm{RH}}$ rises from $3.67\,\mathrm{MeV}$ for BBN alone to $5.96\,\mathrm{MeV}$ when Planck, lensing, and DESI BAO data are included. Here we specify $T_{\mathrm{re}}$ through $\rho_{\mathrm{re}}$ without assuming a particular decay mechanism.} In our numerical calculations, we take $g_{\mathrm{re}}=g_{s,\mathrm{re}}=106.75$ for instantaneous reheating and $T_{\mathrm{re}}=10^{12}$ and $10^2\,\mathrm{GeV}$, and $g_{\mathrm{re}}=g_{s,\mathrm{re}}=10.75$ for $T_{\mathrm{re}}=5\,\mathrm{MeV}$. For each reheating condition, we numerically determine $N$ satisfying Eq.~\eqref{6.6} and evaluate $n_s$ and $r$ at the corresponding horizon-exit point using Eq.~\eqref{2.3}.

\begin{figure}[t]
\centering
\includegraphics[width=120mm]{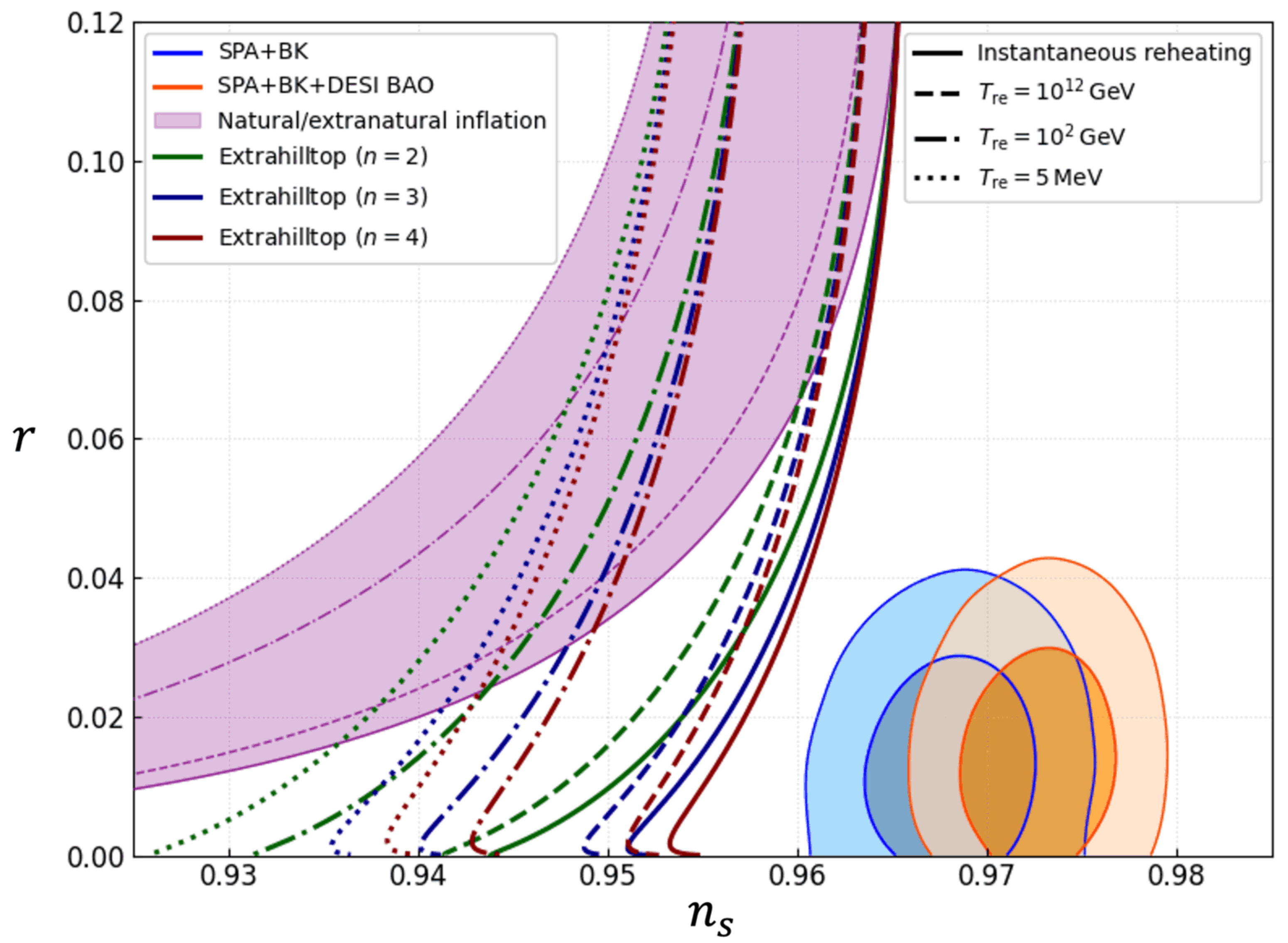}
\caption{The predictions of the minimal $n=2,~3,$ and $4$ extrahilltop inflation models whose potentials satisfy the condition in Eq.~\eqref{6.1} and the natural/extranatural inflation model in the $n_s$~--~$r$ plane. The parameter $\alpha$ is scanned over the range $10^{-12}\leq\alpha\leq1$. The solid curves show instantaneous reheating. The dashed, dash-dotted, and dotted curves correspond to reheating at $T_{\mathrm{re}}=10^{12}\,\mathrm{GeV}$, $10^2\,\mathrm{GeV}$, and $5\,\mathrm{MeV}$, respectively. The purple region represents the predictions of natural/extranatural inflation between instantaneous reheating and reheating at $T_{\mathrm{re}}=5\,\mathrm{MeV}$. The contours correspond to the SPA+BK and SPA+BK+DESI BAO constraints at 68\% and 95\% CL.}
\label{Figure9}
\end{figure}
Fig.~\hyperref[Figure9]{9} shows the predictions of the minimal $n=2,~3,$ and $4$ extrahilltop potentials $V_{\mathrm{eff}, \Lambda}^{(n)}$ in the $n_s$~--~$r$ plane for the reheating conditions described above. Unlike the models with $C_{l=0}=0$ analyzed in Secs.~\hyperref[Sec4]{4} and \hyperref[Sec5]{5}, the models in this section universally approach the large-decay-constant $f$ limit of the natural/extranatural inflaton potential in Eq.~\eqref{2.5} as $\alpha$ decreases. This universal small-$\alpha$ behavior reflects the fact that, after fixing the field-independent contribution, the potentials become approximately quadratic in their inflationary regime. For larger $\alpha$, the prediction trajectories shift toward larger $n_s$ and smaller $r$ relative to those of natural/extranatural inflation, and this deviation becomes more distinct as the order of the lowest-order term increases. Lower reheating temperatures lead to smaller values of $N$, shifting the horizon-exit point toward the potential minimum for a given value of $\alpha$. This results in smaller $n_s$ and larger $r$ in the models considered here. In our numerical calculation, for the reheating temperatures $T_{\mathrm{re}}=10^{12},~10^2\,\mathrm{GeV},$ and $5\,\mathrm{MeV}$, the corresponding values of $N_{\mathrm{re}}$ are approximately $9.1$--$10.6$, $39.9$--$41.4$, and $54.0$--$55.4$, respectively, across the three models within the scanned range of $\alpha$. Simultaneously, the e-folding numbers of inflation decrease to approximately $52.0$--$54.7$, $44.4$--$47.0$, and $41.1$--$43.7$, respectively. Within our potential slow-roll approximation, the maximal value of $N$ over the scanned range of $\alpha$ is approximately $57.4$ for each of the three models and is attained in the limit of instantaneous reheating. Even in this limit, the prediction trajectories for $n=2,~3,$ and $4$ remain outside both the SPA+BK and SPA+BK+DESI BAO allowed regions at 95\% CL.

These results suggest several directions for further analysis and extension of extrahilltop inflation models. First, in this section, we have assumed a matter-like equation of state during reheating and adopted several benchmark values of the reheating temperature. The reheating temperature should ultimately be determined by the energy transfer from the inflaton to the Standard Model or other fields, for instance, through the decay rates of the inflaton in the case of perturbative reheating. Moreover, the effective equation of state should be determined from the evolution of the inflaton and the particles produced during reheating. This requires specifying the interactions of the inflaton with other fields consistently with the underlying higher-dimensional gauge symmetry. Another direction is to examine cases for $n>4$ or for non-minimal bulk matter contents with different charge assignments. As discussed in Sec.~\hyperref[Sec4.1]{4.1}, different charge assignments can modify the shape of the potential even for the same order $n$, thereby modifying the inflationary trajectories. Applying the cancellation mechanism in Eq.~\eqref{3.6} also around the potential minimum may allow us to construct potentials with simultaneously flattened maxima and minima, potentially yielding a larger effective equation of state during reheating. It would also be interesting to examine bulk matter contents that generate nontrivial flat regions in the inflationary regime beyond the local structure around the maximum. A systematic study of these characteristics and extensions is left for future work.
\section{Conclusion} \label{Sec7}
In this work, we have proposed extrahilltop inflation, a class of hilltop inflation models constructed from the effective potential for the Wilson-line phase of a 5D $U(1)$ gauge theory. By imposing algebraic cancellation conditions on the charges and degrees of freedom of bulk matter fields, we can systematically remove arbitrary lower-order terms around an extremum while choosing the extremum to be a local maximum. Since these conditions correspond to the superposition of periodic functions included in the one-loop effective potential for each bulk matter field, we can implement hilltop potentials with flat maxima of arbitrary even order while retaining the protection of the effective potential by the underlying higher-dimensional gauge symmetry.

For the choice $C_{l=0}=0$ and the benchmark values $N=50$ and $60$, we have mainly analyzed the minimal $n=2$ model and compared its inflationary predictions with the latest SPA+BK and SPA+BK+DESI BAO constraints. For small $\alpha$, its $n_s$~--~$r$ trajectory approaches that of quartic hilltop inflation. At fixed $N$ and $r$, higher-order extrahilltop inflation models predict larger $n_s$ than the minimal $n=2$ case. For both benchmark values of $N$, the range of $r$ inside the SPA+BK 95\% contour is wider for the higher-order models. By further imposing the CMB normalization, we translated the observational constraints into the allowed 5D parameter regions. Although the precise allowed regions depend significantly on the gauge coupling, observational data set, compactification, and bulk matter content, we have shown that the cases considered here generally allow the bulk mass to be only a few times larger than the compactification scale, $M_\varphi/M_c\sim\mathcal{O}(1)$, with $M_c$ typically around $10^{-2}M_P$.

For the same choice $C_{l=0}=0$, we have also examined the quantitative reliability of the inflationary predictions with respect to two approximations and the sensitivity to two assumptions. Our estimates indicate that two-loop corrections are small for the gauge couplings relevant to the observationally viable region, assuming that gauge interactions dominate. The leading-winding approximation is reliable for the minimal $n=2$ model with $M_\varphi/M_c=3$ and $6$ in the parameter range examined here. In contrast, relaxing the assumption of degenerate bulk masses can restore the lower-order terms eliminated by the cancellation conditions. Especially in the minimal $n=2$ model, we found that, when the bulk scalar is heavier than the fermions, mass splittings of $O(10^{-2})$ leave the restored quadratic term sufficiently subdominant in the observationally relevant region. We further discussed the validity of treating the compactification radius as constant under the assumed radion-stabilization conditions. For the other choice, in which the field-independent contribution is fixed so that the potential minimum reproduces the observed cosmological constant, we found that the minimal $n=2,3,$ and $4$ models under this condition approach the quadratic large-period limit for small $\alpha$. We also examined their inflationary predictions by accounting for the reheating history. Assuming a matter-like equation of state during reheating, we find $N_{\max}\simeq57.4$ within the scanned range of $\alpha$ in our potential slow-roll approximation. The predictions remain outside the currently observationally allowed regions at $95\%$ CL even in the limit of instantaneous reheating.

These results imply that several complementary steps are required to develop extrahilltop inflation from the present effective setup into more refined setups. First, the most immediate issue is to complete the post-inflationary dynamics of extrahilltop inflation. The reheating temperature and the effective equation of state assumed in Sec.~\hyperref[Sec6]{6} should ultimately be determined by the interactions responsible for the energy transfer from the inflaton to other fields. One possible approach is to consider five-dimensional Chern--Simons terms~\cite{Furuuchi:2013ila}, which may allow energy transfer to Standard Model fields either directly through mixed Chern--Simons interactions or indirectly through kinetic mixing. It would be interesting to examine whether such interactions can arise from the bulk matter fields responsible for the extrahilltop potential without spoiling its flatness. The efficiencies of non-perturbative gauge-field production~\cite{Adshead:2015pva} and Kaluza--Klein particle production~\cite{Yamada:2025gvu} should also be examined in view of the small gauge couplings and large bulk masses considered here. For the choice $C_{l=0}=0$ analyzed in Secs.~\hyperref[Sec4]{4} and \hyperref[Sec5]{5}, an additional mechanism is required to compensate for the negative potential minima. Its implementation should be investigated together with the reheating processes to clarify whether the inflationary predictions obtained in these sections can be retained in a consistent cosmological history.

A second direction is to provide a microscopic origin for the assumptions underlying the minimal construction, such as the degeneracy of the bulk masses and radion stabilization. From a bottom-up perspective, supersymmetry and flavor symmetries may offer ways to realize the required mass relations. It would be interesting to examine how such extensions affect the flatness of the potential and the inflationary predictions. From a different perspective, if the present five-dimensional theory is regarded as an effective theory derived from a more fundamental theory, such as string theory, its bulk matter content may be much richer than that considered here. Because the contributions from heavier bulk matter fields are exponentially suppressed in Eq.~\eqref{3.2}, the extrahilltop potential may arise predominantly from a subset of relatively light fields satisfying the required mass and charge relations. Our construction may therefore provide some insight into the matter spectra of such underlying theories. Compactification from six dimensions may provide a geometric origin for the five-dimensional bulk masses through quantized momenta along an additional compact direction. Alternatively, retaining additional Wilson-line degrees of freedom in the four-dimensional effective theory may allow a generalization of extrahilltop inflation~\cite{Inami:2010ke}. Also, the radion could be stabilized by the Casimir energy of bulk matter fields~\cite{Abe:2014eia} or by an independent bulk scalar sector~\cite{Santos:2007yka}. In either case, it is important to examine the stability of the compactification radius throughout inflation, since radion dynamics may modify the inflationary predictions even if the cancellation conditions are maintained.

Finally, viewed from a different angle, the minimal extrahilltop inflation models studied here can also serve as anchor points in a broader space of multi-harmonic potentials, commonly called multi-natural inflation models~\cite{Czerny:2014wza,Czerny:2014qqa,Higaki:2014pja}. It would be interesting to systematically explore this space, both with and without imposing the cancellation conditions considered here, to identify observationally viable potentials once their post-inflationary evolution is properly taken into account. For each such potential, one could then investigate its possible microscopic realizations by systematically classifying non-degenerate bulk mass spectra, non-minimal matter contents, and alternative charge assignments, including higher-order cases with $n>4$.
\section*{Acknowledgement}
The authors are grateful to the students and faculty members of Theory of Subatomic Physics and Astrophysics at Kyushu University for helpful discussions and support, and to Takuya Hirose for his valuable comments. This work was supported by JST SPRING, Japan Grant Number JPMJSP2136. K.K. acknowledges OpenAI for providing access to AI tools through the ChatGPT for Academic Researchers program. The authors used ChatGPT (OpenAI) to assist in preparing and revising the manuscript, searching the literature, and exploring possible directions for future research. The authors reviewed the AI-assisted content and take full responsibility for the scientific content of this work.
\phantomsection
\section*{Appendix~A} \label{AppA}
We derive the small-$\alpha$ behavior discussed around Eq.~\eqref{4.6}, using the potential $V_{\mathrm{eff}}^{(n)}(\theta_5)=V_0f_n(\theta_5)$ with the charge normalization $q=1$. We denote the field value at $f_n(\theta_5)=0$ as $\theta_{\infty,n}$ and define $\Delta\equiv\theta_{\infty,n}-\theta_5>0$ as the deviation from the point at $f_n(\theta_{\infty,n})=0$ and $f_n^\prime(\theta_{\infty,n})\neq 0$ for the minimal models with $C_{l=0}=0$ considered here. In the neighborhood of $\theta_{\infty,n}$ where the slow-roll parameters diverge, the potential can be expanded as follows:
\begin{align}
f_n(\theta_5)=-f_n^\prime(\theta_{\infty,n})\Delta\left[1+p_n\Delta+\mathcal{O}(\Delta^2)\right], \label{A.1} \tag{A.1}
\end{align}
where $p_n\equiv -f_n^{\prime\prime}(\theta_{\infty,n})/\left(2f_n^\prime(\theta_{\infty,n})\right)$ is a subleading coefficient. Using this expansion of the potential at $f_n(\theta_{\infty,n})=0$, the slow-roll parameters are given as follows:
\begin{align}
\varepsilon(\theta_5)=\frac{\alpha}{2\Delta^2}\left[1+2p_n\Delta+\mathcal{O}(\Delta^2)\right], \qquad \eta(\theta_5)=\alpha\left[\frac{2p_n}{\Delta}+\mathcal{O}(1)\right]. \label{A.2} \tag{A.2}
\end{align}
As a result, the approximate conditions that inflation ends, either $\varepsilon(\theta_{\mathrm{end}})=1$ or $\left|\eta(\theta_{\mathrm{end}})\right|=1$, give
\begin{align}
\theta_{\mathrm{end}}=\theta_{\infty,n}-\Delta_{\mathrm{end}}\simeq
\begin{dcases}
\theta_{\infty,n}-\sqrt{\frac{\alpha}{2}}-\frac{p_n}{2}\alpha+\mathcal{O}(\alpha^{3/2}) & \text{if $\varepsilon=1$,} \\
\theta_{\infty,n}-2\left|p_n\right|\alpha+\mathcal{O}(\alpha^2) & \text{if $\left|\eta\right|=1$,} \label{A.3} \tag{A.3}
\end{dcases}
\end{align}
where $\Delta_{\mathrm{end}}$ is denoted as the deviation from $\theta_{\infty,n}$ at the end of inflation. For sufficiently small $\alpha$, $\theta_{\mathrm{end}}$ determined by $\varepsilon=1$ is smaller than that for $\left|\eta\right|=1$. Since $\Delta$ decreases as the inflaton rolls toward $\theta_{\infty,n}$, as mentioned in the caption of Fig.~\hyperref[Figure1]{1}, the condition $\varepsilon=1$ is therefore reached first in the small-$\alpha$ regime.

We next determine the field value at the horizon exit from the e-folding number. Using Eq.~\eqref{A.1}, the integration in Eq.~\eqref{4.6} is expanded as
\begin{align}
N&=\frac{1}{\alpha}\int^{\Delta_*}_{\Delta_{\mathrm{end}}}\left[\Delta-p_n\Delta^2+\mathcal{O}(\Delta^3)\right]d\Delta=\frac{\Delta_*^2-\Delta_{\mathrm{end}}^2}{2\alpha}-\frac{p_n}{3\alpha}\left(\Delta_*^3-\Delta_{\mathrm{end}}^3\right)+\mathcal{O}(\alpha), \label{A.4} \tag{A.4}
\end{align}
where $\Delta_*$ is denoted as the deviation from $\theta_{\infty,n}$ at the horizon exit. Thus, the field value at the horizon exit is
\begin{align}
\theta_*=\theta_{\infty,n}-\sqrt{\alpha\left(2N+\frac{1}{2}\right)}-\frac{p_n}{3}\left(2N+\frac{1}{2}+\frac{1}{\sqrt{4N+1}}\right)\alpha+\mathcal{O}(\alpha^{3/2}). \label{A.5} \tag{A.5}
\end{align}
At leading order in the sufficiently small-$\alpha$ regime, the integral interval required to obtain a fixed e-folding number is $\Delta_*-\Delta_{\mathrm{end}}\propto\sqrt{\alpha}$ and decreases as $\alpha$ becomes smaller, while both $\theta_{\mathrm{end}}$ and $\theta_*$ approach $\theta_{\infty,n}$.

Substituting Eq.~\eqref{A.5} into Eq.~\eqref{A.2} gives the leading behavior of the slow-roll parameters:
\begin{align}
\varepsilon(\theta_*)=\frac{1}{4N+1}\left[1+\frac{2\sqrt{2}}{3}p_n\left(\sqrt{4N+1}-\frac{1}{4N+1}\right)\sqrt{\alpha}+\mathcal{O}(\alpha)\right], \quad \eta(\theta_*)=\frac{2\sqrt{2}}{\sqrt{4N+1}}p_n\sqrt{\alpha}+\mathcal{O}(\alpha). \label{A.6} \tag{A.6}
\end{align}
The spectral index $n_s$ of the primordial scalar perturbation and the tensor-to-scalar ratio $r$ are therefore given by
\begin{gather}
n_s=1-\frac{6}{4N+1}+\frac{4\sqrt{2}}{(4N+1)^2}p_n\sqrt{\alpha}+\mathcal{O}(\alpha), \label{A.7} \tag{A.7} \\
r=\frac{16}{4N+1}+\frac{32\sqrt{2}}{3}p_n\left[\frac{1}{\sqrt{4N+1}}-\frac{1}{(4N+1)^2}\right]\sqrt{\alpha}+\mathcal{O}(\alpha). \label{A.8} \tag{A.8}
\end{gather}
In the limit $\alpha\to0$ at fixed $N$, these results indicate that inflationary predictions of extrahilltop potentials with $C_{l=0}=0$ approach those of a linear potential, $n_s\to1-6/(4N+1)$ and $r\to16/(4N+1)$. For large $N$, these expressions reduce to $n_s\simeq1-3/(2N)$ and $r\simeq4/N$, as in the quartic hilltop inflation model considered here~\cite{Dimopoulos:2020kol,Hoffmann:2021vty}. The subleading coefficient $p_n$ depends on the order of the lowest-order term of extrahilltop potentials. For the minimal models considered here, we obtain numerically $p_2\simeq-0.2825$, $p_3\simeq-0.4970$, and $p_4\simeq-0.6788$, so that the magnitude of $p_n$ increases for the higher-order cases considered here. This dependence affects the tensor-to-scalar ratio $r$ more strongly than the spectral index $n_s$, decreasing $r$ while leaving $n_s$ nearly unchanged as the order of the lowest term increases.
\end{document}